\documentclass[journal]{IEEEtran}

\usepackage{amsmath,amssymb,amsthm,booktabs}
\usepackage{tabularx}
\usepackage{algorithm,algpseudocode}
\usepackage{graphicx}
\graphicspath{{figures/}{../figures/}}

\usepackage{microtype}
\usepackage[numbers,sort&compress]{natbib}
\usepackage{url}
\usepackage[hidelinks]{hyperref}

\newcommand{\CN}{\mathrm{CN}}
\newcommand{\E}{\mathbb{E}}
\newcommand{\Var}{\operatorname{Var}}

\newcommand{\R}{\mathbb{R}}
\newcommand{\C}{\mathbb{C}}
\newcommand{\indep}{\perp\!\!\!\perp}

\theoremstyle{plain}
\newtheorem{theorem}{Theorem}
\newtheorem{proposition}[theorem]{Proposition}
\newtheorem{lemma}[theorem]{Lemma}
\newtheorem{corollary}[theorem]{Corollary}
\theoremstyle{definition}

\newtheorem{assumption}[theorem]{Assumption}
\newtheorem{example}[theorem]{Example}
\theoremstyle{remark}
\newtheorem{remark}[theorem]{Remark}

\begin{document}

\title{Cross-Bicoherence as a Coefficient of Determination:\\
Pivotal Inference and Its Exactness Boundary}

\author{Takeshi~Abe%
\thanks{T.~Abe is with AI Systems Medicine Research and Training Center,
Graduate School of Medicine and University Hospital, Yamaguchi University, Ube, Yamaguchi 755--8505,
Japan (e-mail: t.abe@yamaguchi-u.ac.jp).}%
}

\markboth{}{}

\maketitle

\begin{abstract}
The Kim--Powers coherence-type cross-bicoherence is the coefficient of
determination $R^2$ of a complex regression without intercept: the
third-frequency ordinates are regressed on window-wise products of
the first two, and only the response is restricted. Given the
regressors, $\hat b^2$ is exactly $\mathrm{Beta}(1,N-1)$ and its
odds rescaled by $N-1$ are exactly $F(2,2(N-1))$. Both laws hold for any
radial law and inputs when the response direction is uniform and
independent of its length and the regressors. The null $p$-value is
$(1-\hat b^2)^{N-1}$ and the rescaled statistic is ancillary. Within the
spherical class a non-Gaussian residual rules out the noncentral $F$ law
at every sample size, and with i.i.d.\ segments the null condition holds
only for a circular complex Gaussian. Under a quadratic-transfer
alternative the rescaled statistic is exactly noncentral $F$ given the
regressors, with noncentrality proportional to the realized regressor
energy for any residual direction and any common gain. Inversion gives
exact intervals for the coupling ratio and the coherence-type population
cross-bicoherence $b^2$; the second needs the input scale except under a
stated input energy law. The same theory gives a power function, a
segment-count design rule and a closed-form variance-stabilized
interval. Both exact $b^2$ intervals stay within $0.005$ of nominal in every
simulated cell under that law. At $b^2=0.8$ the Elgar--Sebert
$a\chi^2$, two large-sample noncentral-$\chi^2$ and Wald intervals
cover as little as $0.50$, $0.48$, $0.76$ and $0.73$. Phase randomization tests
$b^2=0$ exactly but cannot be inverted.
\end{abstract}


\section{Introduction}\label{sec:intro}

Bispectral analysis tests whether three frequency components of a
signal, or of a pair of signals, are coupled by a quadratic
nonlinearity. For a triple $f_1,f_2,f_3=f_1+f_2$ the usual summary
is the \emph{bicoherence}, a normalized complex third-order moment
\citep{HeThomson2010}. It is used to
characterize nonlinear wave interactions in plasma turbulence
\citep{KP1979}, ocean surface waves \citep{ElgarGuza1988,ElgarSebert1989},
middle-atmospheric wave interactions \citep{HeForbes2022}, and
cross-frequency coupling in electrophysiological data
\citep{SiuChon2009,Abe2024}, where bicoherence is one of the features
from which the bispectral index of anaesthetic depth is computed
\citep{SiglChamoun1994}.

The population target has two standard normalizations. Let
\begin{equation}\label{eq:bpop}
B_{XYZ}(f_1,f_2)
=\E\bigl[\tilde X(f_1)\,\tilde Y(f_2)\,\overline{\tilde Z(f_3)}\bigr],
\qquad f_3=f_1+f_2,
\end{equation}
be the \emph{cross-bispectrum} \citep{LiiHelland1981} and let
$S_X(f_1)=\E|\tilde X(f_1)|^2$, $S_Y(f_2)=\E|\tilde Y(f_2)|^2$,
$S_Z(f_3)=\E|\tilde Z(f_3)|^2$ be the one-dimensional power spectra,
with the normalized discrete Fourier transform (DFT).
The \emph{product-of-spectra} (Haubrich) normalization of the statistical
time-series literature \citep{HinichWolinsky2005,Brillinger2001} and the
\emph{coherence-type} normalization of \citet{KP1979}, commonly called
``Kim--Powers'' \citep{ElgarGuza1988,HinichWolinsky2005}, give two
definitions of the \emph{population cross-bicoherence},
\begin{subequations}\label{eq:b2both}
\begin{align}
b^2_{\mathrm H}(f_1,f_2)
&=\frac{|B_{XYZ}(f_1,f_2)|^2}
{S_X(f_1)\,S_Y(f_2)\,S_Z(f_3)},\label{eq:b2pop}\\
b^2_{\mathrm{KP}}(f_1,f_2)
&=\frac{|B_{XYZ}(f_1,f_2)|^2}
{\E|\tilde X(f_1)\tilde Y(f_2)|^2\,S_Z(f_3)}.\label{eq:b2kp}
\end{align}
\end{subequations}
Both vanish whenever the three ordinates are jointly Gaussian, so they
respond only to quadratic phase coupling. By the Cauchy--Schwarz
inequality $b^2_{\mathrm{KP}}$ lies in $[0,1]$ \citep{KP1979};
$b^2_{\mathrm H}$ is not bounded by one in general
\citep{HinichWolinsky2005}. The two coincide when
$\E|\tilde X(f_1)\tilde Y(f_2)|^2=S_X(f_1)S_Y(f_2)$, in particular for
independent input ordinates; \citet{HinichWolinsky2005} argue that they
are not equivalent in general.

Each normalization has a sample form computed from $N$ segments, with
every expectation replaced by a segment average: the Haubrich estimator
\citep{Haubrich1965,SiuChon2009} and the coherence-type estimator. Their
sampling distributions differ. This paper studies the coherence-type
estimator and its population value $b^2_{\mathrm{KP}}$, written $b^2$
from here on.

Inference for either normalization has been asymptotic since
\citet{Haubrich1965}: an exponential-like null and a noncentral
$\chi^2$ alternative as $N\to\infty$ \citep{Hinich1982}. Finite-$N$
practice has relied on degrees-of-freedom rules of thumb
\citep{ElgarGuza1988}, the $a\chi^2$ approximation of
\citet{ElgarSebert1989}, or phase-randomizing surrogates
\citep{SiuChon2009,Abe2024}; the $a\chi^2$ approximation gives
approximate confidence limits, and none yields an exact confidence
region.

The coherence-type bicoherence has been described as a regression
goodness of fit, but its exact sampling distribution as a function of
the coupling has not, to our knowledge, been given.
\citet{KP1979} introduce it as the goodness of fit of the quadratic
regression $X_m=AX_kX_l+\epsilon$, obtain $A$ by least squares, read
$b^2$ as the fraction of sum-frequency power due to the coupling, and
remark that ``it is not straightforward to compute the statistical
variability of the bicoherence spectrum estimator,'' estimating its
variance by neglecting the variability of the denominator. At the sample
level, the window-wise regression of the third-frequency
ordinates on the products of the first two is a complex linear
regression \emph{without intercept}, and the estimator is exactly its
coefficient of determination, $R^2=\|P_az\|^2/\|z\|^2$; the denominator
variability that they set aside is what makes the exact law possible.

This yields four results.
\begin{enumerate}
\item A closed-form exact null $p$-value,
$p=(1-\hat b^2)^{N-1}$, with no nuisance parameter: spectral
levels, segment length, any fixed taper (at sidelobe order),
cross-spectral structure; at large $N$ its $95\%$ point is
$1-0.05^{1/(N-1)}\approx3/N$, so the familiar $6/(2N)$ bound, at $2N$
degrees of freedom, is the leading term.
\item An exact confidence interval for the coupling ratio
$\tau=|c|^2/\sigma^2$ and, when the input scale is known, for $b^2$,
obtained by inverting the noncentral-$F$ family in one dimension and
exact rather than approximate in the complex, no-intercept,
one-predictor setting; under a condition on the input ordinal energies
(independent circular Gaussian ordinates suffice) the scale can be
integrated out, giving a scale-free interval for $b^2$
(Corollary~\ref{cor:nufree}).
\item A power function, closed form at a given regressor energy and
averaged over the input energy law of Corollary~\ref{cor:nufree}; a
design rule for the number of independent segments needed to detect a
coupling of strength $b^2$; and variance-stabilizing transforms, one of
which approximates the scale-free interval in closed form.
\item The \emph{exactness boundary} (Table~\ref{tab:boundary}): the response-side
condition is reduced to the joint law of the projection on the regressor
and the residual energy; the null holds for every radial law
(Proposition~\ref{prop:nullchar}), a sufficient condition that i.i.d.\
segments meet only with a circular complex Gaussian response
(Corollary~\ref{cor:nullsharp}), while within the spherical class a
non-Gaussian residual rules out the noncentral $F$ at every sample size
(Proposition~\ref{prop:sharp}). No condition is imposed on the two input
channels, apart from the ordinal energy law assumed by the scale-free
interval (Section~\ref{sec:input}).
\end{enumerate}
In practice the test needs only $\hat b^2$.

\emph{Relation to prior work.} The squared sample coherence
has been exact since \citet{AmosKoopmans1963}, and
inverting that law gives the exact coherence interval of
\citet{WangTang2004}; the bicoherence interval here is the analogue,
but the regressor is a product of ordinates rather than a Gaussian
ordinate, so the classical interval does not transfer (Section~\ref{sec:classical}).
Whereas the $a\chi^2$ fit of \citet{ElgarSebert1989}
gives approximate confidence limits for the bicoherence, the
contribution here is the exactness of the interval and the conditions
under which it holds, not a new interval; since no scaled chi-square
has the $F$ shape, the approximate route cannot be made exact by a
better fit. \citet{HeForbes2022} read the coherence-type bicoherence
as a complex correlation coefficient. The reading is stated in
expectations, so it identifies the population value but not the
estimator computed from $N$ segments: a centred sample correlation and
the uncentred ratio \eqref{eq:est} have the same population value, and
the reading gives the sampling law of neither.
Section~\ref{sec:discussion} states its sample form and compares the
finite-sample laws.

Section~\ref{sec:setup} fixes the setting and states the $R^2$
identity; Section~\ref{sec:theory} proves the exact null and
noncentral-$F$ laws; Section~\ref{sec:boundary} consolidates the
exactness boundary; Section~\ref{sec:inference} develops the intervals,
power and design; and Sections~\ref{sec:sim}--\ref{sec:conclusion}
report the simulations, the comparisons with previous practice, and
the practical guidance. Full proofs are in the Supplemental Material.

\section{Problem Formulation and the \texorpdfstring{$R^2$}{R2}
Identity}\label{sec:setup}

\subsection{Segments and ordinates}

Let $X,Y,Z$ be real-valued weakly stationary processes sampled at rate
$F_s$. The record is divided into $N\ge2$ segments of $L$ points each. For
segment $k$ we write $\tilde X_k(\cdot),\tilde Y_k(\cdot),\tilde Z_k(\cdot)$
for the normalized DFT ordinates
$\tilde X_k(f)=L^{-1/2}\sum_{t=0}^{L-1}X_{k,t}e^{-2\pi i ft/F_s}$ of the three
channels; the segment length $L$ and the taper, if any, are the same for
every segment. With this scaling $|\tilde X_k(f)|^2$ is the periodogram
and, up to leakage, its mean is the power spectral density per unit of
$f/F_s$. Throughout, a hat marks an estimator, an overline a complex
conjugate, a tilde a Fourier ordinate, and a check the unit vector in the
direction of a nonzero vector, $\check a=a/\|a\|$. We consider a
bifrequency $(f_1,f_2)$ with
$f_3=f_1+f_2$, chosen so that $f_1,f_2,f_3$ are all non-degenerate
(neither $0$ nor $F_s/2$) and distinct from one another modulo $F_s$.
This is the set of pairs that the quadrant
construction of \texttt{rhosa} \citep{rhosa} returns; degenerate ordinates are real rather than
circular complex and are excluded throughout
(see Section~\ref{sec:discussion}).

The coherence-type cross-bicoherence studied here is
\begin{equation}\label{eq:est}
\hat b^2(f_1,f_2)
=\frac{\bigl|\sum_{k=1}^{N}a_k\bar z_k\bigr|^2}
{\bigl(\sum_{k=1}^{N}|a_k|^2\bigr)\bigl(\sum_{k=1}^{N}|z_k|^2\bigr)},
\end{equation}
with $a_k=\tilde X_k(f_1)\tilde Y_k(f_2)$ and
$z_k=\tilde Z_k(f_3)$, and conjugates placed on the appropriate factors in quadrants II--IV so
that the coupled product always has the form of a complex product of
three ordinates. Every quadrant is, after relabeling and conjugation,
the same algebraic object: one complex regressor $a_k$ and one complex
response $z_k$. The auto-bicoherence is the special case
$a_k=\tilde X_k(f_1)\tilde X_k(f_2)$, $z_k=\tilde X_k(f_3)$. The Haubrich
product form differs only in the denominator: it divides by the product of
the three average periodograms,
\begin{equation}\label{eq:haubrich}
\hat b^2_{\mathrm H}(f_1,f_2)
=\frac{\bigl|\frac1N\sum_{k=1}^{N}\tilde X_k(f_1)\tilde Y_k(f_2)\overline{\tilde Z_k(f_3)}\bigr|^2}
{\hat S_X(f_1)\hat S_Y(f_2)\hat S_Z(f_3)},
\end{equation}
with $\hat S_X(f)=\frac1N\sum_{k=1}^{N}|\tilde X_k(f)|^2$, likewise
$\hat S_Y,\hat S_Z$, and $Y=Z=X$ in the auto form; see Section~\ref{sec:haubrich}.

\subsection{The coefficient-of-determination identity}

Consider the complex linear regression \emph{without intercept}
\begin{equation}\label{eq:reg}
z_k=c\,a_k+e_k,\qquad k=1,\dots,N,
\end{equation}
with $c\in\C$ unknown and $a=(a_1,\dots,a_N)\in\C^N$ the realized
regressor vector. Its coefficient of determination is the ratio of the
squared norm of the fitted vector to that of the response,
\begin{equation}\label{eq:r2}
R^2(a,z)=\frac{|\langle a,z\rangle|^2}{\|a\|^2\|z\|^2},
\qquad \langle a,z\rangle=\sum_{k=1}^{N}\bar a_k z_k .
\end{equation}
Writing $P_a=aa^{*}/\|a\|^2$ for the orthogonal projector onto
$\operatorname{span}_{\C}\{a\}$ (with $a^{*}$ the conjugate transpose),
the orthogonal decomposition is
\begin{equation}\label{eq:pyth}
\|z\|^2=\frac{|\langle a,z\rangle|^2}{\|a\|^2}+\|z_\perp\|^2,
\qquad z_\perp=(I-P_a)z,
\end{equation}
so that $1-R^2=\|z_\perp\|^2/\|z\|^2$. Note that $P_a$ has complex rank
one, i.e.\ real rank two, which produces the numerator
degrees of freedom $2$ below.

\begin{proposition}[Identity]\label{prop:identity}
For all $a,z\in\C^N$ with $a\neq0$ and $z\neq0$, the right-hand side of
\eqref{eq:est} equals $R^2(a,z)$. Hence the cross-bicoherence is exactly
the coefficient of determination of regressing the third-frequency
ordinates on the window-wise products of the first two.
\end{proposition}

\begin{proof}
Both expressions equal
$|\sum_k\bar a_kz_k|^2/(\sum_k|a_k|^2\sum_k|z_k|^2)$.
\end{proof}

The factor $\|a\|^2$ in the denominator of \eqref{eq:est} removes the
random scale of the regressor. The next lemma records the reduction and the two invariances that this buys;
neither invariance involves a probability model for $z$.

\begin{lemma}[Reduction]\label{lem:reduction}
Let $u=\langle\check a,z\rangle$ and
$W=\|z_\perp\|^2=\|z\|^2-|u|^2$. Then
\begin{equation}\label{eq:reduction}
\hat b^2=\frac{|u|^2}{|u|^2+W},
\qquad
Q=(N-1)\frac{\hat b^2}{1-\hat b^2}=(N-1)\frac{|u|^2}{W}.
\end{equation}
Consequently, conditionally on $a$, the law of $Q$, and with it every
distributional statement of this paper about $\hat b^2$, depends on
$z$ only through the joint law of the pair $(|u|^2,W)$. In particular it
is invariant under $z_\perp\mapsto Vz_\perp$ for any unitary $V$ of
the orthogonal complement $a^{\perp}$ of $\operatorname{span}_{\mathbb{C}}\{a\}$,
and under a common rescaling $z\mapsto\lambda z$ with
$\lambda\neq0$; both $V$ and $\lambda$ may depend on $a$ but not on $z$.
\end{lemma}

\begin{proof}
The first identity is
\eqref{eq:r2} with $\|z\|^2$ split by \eqref{eq:pyth}, and the second
multiplies $|u|^2/W$ by $N-1$ using
$1-\hat b^2=W/(|u|^2+W)$. A unitary $V$ on $a^{\perp}$ fixes
$\langle a,z\rangle$ and preserves the norm of $z_\perp$, while a
rescaling multiplies $|u|^2$ and $W$ by the same $|\lambda|^2$, which
cancels in both ratios.
\end{proof}

\subsection{Reference models}

Exactness below is relative to the stated reference models, as
the classical $F$-test for coherence is exact under
Gaussian white inputs. Both models constrain the \emph{response} side
only; Section~\ref{sec:boundary} states these conditions and their
sharpness.

\begin{assumption}[Reference null]\label{ass:null}
The response vector $z=(z_1,\dots,z_N)$ is independent of the regressor
vector $a$, the $N$ segments are independent stretches, and
$z_k\sim\CN(0,\sigma_Z^2)$ i.i.d.\ across $k$. In particular
$z/\|z\|$ is uniform on the complex unit sphere of $\C^N$ and independent
of $\|z\|$ \citep{Delmas2025}.
\end{assumption}

\begin{assumption}[Reference alternative]\label{ass:alt}
For the coupled pair, $z_k=c\,a_k+e_k$ with $e_k\sim\CN(0,\sigma^2)$
i.i.d.\ and independent of the regressor vector $a$, and with $c\neq0$.
\end{assumption}

Since $a_k$ is determined by the observed
first two channels, inference about the third is conditional on them.

\section{Exact Distributional Theory}\label{sec:theory}

\subsection{The exact null law}\label{sec:null}

\begin{theorem}[Exact null]\label{thm:null}
Under Assumption~\ref{ass:null}, conditionally on the realized
regressors $\{a_k\}$ with $a\neq0$,
\begin{enumerate}
\item[(i)] $\hat b^2\sim\mathrm{Beta}(1,N-1)$ exactly;
\item[(ii)] $Q\sim F(2,2(N-1))$ exactly;
\item[(iii)] the pointwise null $p$-value is
$p=\Pr(Q\ge q_{\mathrm{obs}})=(1-\hat b^2)^{N-1}$ in closed form,
where $q_{\mathrm{obs}}$ is the observed value of $Q$.
\end{enumerate}
Moreover $Q$ is ancillary: its conditional law involves no nuisance
parameter.
\end{theorem}

\begin{proof}[Proof sketch]
Write $\sigma^2=\sigma_Z^2$ and $z=e\sim\CN(0,\sigma^2I)$ independent
of $a$. By \eqref{eq:pyth}, with $e_\perp=(I-P_a)e$,
\begin{equation}\label{eq:b2ratio}
\hat b^2=\frac{|\langle a,e\rangle|^2/\|a\|^2}
{|\langle a,e\rangle|^2/\|a\|^2+\|e_\perp\|^2}.
\end{equation}
Set $U_1=2|\langle a,e\rangle|^2/(\sigma^2\|a\|^2)$ and
$U_2=2\|e_\perp\|^2/\sigma^2$. Since
$\langle a,e\rangle\sim\CN(0,\sigma^2\|a\|^2)$ and
$2|G|^2\sim\chi^2(2)$ for $G\sim\CN(0,1)$, $U_1\sim\chi^2(2)$; since
$e_\perp$ is a circular complex Gaussian on the
$(N-1)$-complex-dimensional subspace $a^\perp$,
$U_2\sim\chi^2(2(N-1))$. The projections $P_ae$ and $(I-P_a)e$ are
independent (Section~S1.1), so $U_1\indep U_2$. Hence
$\hat b^2=U_1/(U_1+U_2)\sim\mathrm{Beta}(1,N-1)$ by the beta--gamma
identity (Section~S1.2), and
$Q=(N-1)U_1/U_2\sim F(2,2(N-1))$. The survival function of
$\mathrm{Beta}(1,N-1)$ is $(1-w)^{N-1}$, which gives (iii). No step uses
the law of $a$, so $Q$ is ancillary.
\end{proof}

\subsection{The exact noncentral-\texorpdfstring{$F$}{F} law}\label{sec:alt}

To infer the strength of coupling we need the law of $Q$ when the third
channel is driven by the product of the first two. Assumption~\ref{ass:alt}
describes this case as a nonzero quadratic transfer function acting on the
regressor.

For independent $A\sim\chi'^2(2,\lambda)$ and $V\sim\chi^2(2m)$, the
\emph{noncentral-$F$ law} $F(2,2m,\lambda)$ is the law of
$(A/2)/(V/(2m))$. Under Assumption~\ref{ass:alt}, the \emph{coupling
ratio} is $\tau=|c|^2/\sigma^2$, the \emph{noncentrality} is
$\lambda(a)=2|c|^2\|a\|^2/\sigma^2$, and the \emph{input spectral scale}
is $\nu_a=\E|a_k|^2$; the value of this scale supplied to the procedure
of Section~\ref{sec:inference} is denoted $\nu$. The \emph{plug-in
noncentrality} is the value of $\lambda(a)$ at $\|a\|^2=N\nu_a$.

\begin{theorem}[Exact alternative]\label{thm:alt}
Under Assumption~\ref{ass:alt} with $c\neq0$:
\begin{enumerate}
\item[(i)] conditionally on the realized regressors $\{a_k\}$,
\begin{equation}\label{eq:ncf}
Q=\frac{(N-1)\hat b^2}{1-\hat b^2}
\;\sim\;
F\bigl(2,\,2(N-1),\,\lambda(a)\bigr),
\end{equation}
and, since $\|a\|^2$ is observed, \eqref{eq:ncf} is exactly a pivot
family for $\tau$;
\item[(ii)] the population value of the coherence-type estimator is
$b^2=\tau\nu_a/(1+\tau\nu_a)$ (cf.\ Proposition~\ref{prop:pop}(ii)),
which equals $b^2_{\mathrm H}$ \eqref{eq:b2pop} when
$\nu_a=S_X(f_1)S_Y(f_2)$, as for independent input ordinates;
\item[(iii)] the plug-in noncentrality is
\begin{equation}\label{eq:plugin}
\lambda(a)\big|_{\|a\|^2=N\nu_a}=\frac{2N\,b^2}{1-b^2},
\end{equation}
and, if the $|a_k|^2$ are i.i.d.\ with finite variance, it differs from
$\lambda(a)$ by a relative error of order $N^{-1/2}$.
\end{enumerate}
\end{theorem}

\begin{proof}[Proof sketch]
Write $z=ca+e$ with $a$ fixed and $e\sim\CN(0,\sigma^2I)$. The residual
of $z$ on $a$ is $e_\perp=(I-P_a)e$, so \eqref{eq:pyth} gives
\[
\hat b^2=\frac{|\langle a,z\rangle|^2}
{|\langle a,z\rangle|^2+\|a\|^2\|e_\perp\|^2}.
\]
Put $W=\langle a,z\rangle/(\sigma\|a\|)=\|a\|c/\sigma+G$ with
$G\sim\CN(0,1)$; then $A:=2|W|^2\sim\chi'^2(2,\lambda(a))$ with
$\lambda(a)=2|c|^2\|a\|^2/\sigma^2$ by Lemma~\ref{lem:ncp}. By the
projection argument (Section~S1.1),
$U_2:=2\|e_\perp\|^2/\sigma^2\sim\chi^2(2(N-1))$ is independent of
$A$. Therefore
$Q=(N-1)A/U_2=(A/2)/(U_2/(2(N-1)))\sim F(2,2(N-1),\lambda(a))$, which is
the definition of the noncentral-$F$ law.

For the plug-in, Chebyshev's inequality gives
$\|a\|^2=N\nu_a(1+O_p(N^{-1/2}))$ for i.i.d.\ $|a_k|^2$ of finite
variance; substituting into $\lambda(a)$ with
$|c|^2\nu_a/\sigma^2=b^2/(1-b^2)$ gives (iii).
\end{proof}

\begin{lemma}[Squared modulus of a noncentral complex Gaussian]
\label{lem:ncp}
If $W\sim\CN(\mu,1)$, meaning $W_1=\operatorname{Re}W\sim
N(\operatorname{Re}\mu,\tfrac12)$ and
$W_2=\operatorname{Im}W\sim N(\operatorname{Im}\mu,\tfrac12)$ are
independent, then $2|W|^2\sim\chi'^2(2,\lambda)$ with
$\lambda=2|\mu|^2$.
\end{lemma}

\begin{proof}
Write $2|W|^2=(\sqrt2\,W_1)^2+(\sqrt2\,W_2)^2$, where
$\sqrt2\,W_j\sim N(\sqrt2\,\mu_j,1)$ are independent; the noncentrality
is the sum of squared means, $2|\mu|^2$.
\end{proof}

\begin{proposition}[Population value under white inputs]\label{prop:pop}
Under white independent inputs and the quadratic transfer
$z_k=ca_k+e_k$ with $a_k=\tilde X_k(f_1)\tilde Y_k(f_2)$ (or
$\tilde X_k(f_1)\tilde X_k(f_2)$ in the auto case), $\nu_a=\E|a_k|^2$ and
$\E|e_k|^2=\sigma^2$:
\begin{enumerate}
\item[(i)] $\E[\bar a_kz_k]=c\,\nu_a$;
\item[(ii)] the population value of the coherence-type estimator
\eqref{eq:est} is
\[
b^2_{\mathrm{KP}}
=\frac{|\E[\bar a_kz_k]|^2}{\E|a_k|^2\,\E|z_k|^2}
=\frac{|c|^2\nu_a}{|c|^2\nu_a+\sigma^2};
\]
\item[(iii)] the population value of the Haubrich product-form
estimator is $b^2_{\mathrm H}=b^2_{\mathrm{KP}}$.
\end{enumerate}
Under the reference model, \eqref{eq:b2pop} is therefore
$|c|^2\nu_a/(|c|^2\nu_a+\sigma^2)$.
\end{proposition}

\begin{proof}
(i) By circularity $\E a_k=\E e_k=0$, so independence gives
$\E[\bar a_k(ca_k+e_k)]=c\,\E|a_k|^2+\E\bar a_k\,\E e_k=c\nu_a$.
(ii) $\E|z_k|^2=|c|^2\nu_a+\sigma^2$, so the ratio is
$|c|^2\nu_a^2/\bigl(\nu_a(|c|^2\nu_a+\sigma^2)\bigr)=b^2$.
(iii) The product-form value is \eqref{eq:b2pop}, where
$B_{XYZ}=\E[a_k\bar z_k]=\bar c\,\nu_a$ by (i) and
$S_Z(f_3)=\E|z_k|^2$. The input ordinates are independent (in the auto
case, for a white Gaussian input at distinct non-degenerate $f_1,f_2$), so
$S_X(f_1)S_Y(f_2)=\E|a_k|^2=\nu_a$ and the ratio is that of (ii).
\end{proof}

Theorem~\ref{thm:alt} is conditional on $a$; the unconditional law of
$\hat b^2$ depends on the law of $\|a\|^2$. If the regressor is itself a
complex Gaussian ordinate, $a_k=\tilde X_k$ and $z_k=\tilde Y_k$ with
$\tilde X_k\stackrel{\text{iid}}{\sim}\CN(0,\nu_a)$, then
\eqref{eq:est} is the magnitude-squared-coherence (MSC) estimator, $b^2$
is the population MSC, and $\|a\|^2/\nu_a\sim\Gamma(N,1)$. Averaging
\eqref{eq:ncf} over this law gives
\begin{equation}\label{eq:wtmix}
\begin{split}
\Pr_{b^2}(\hat b^2\le x)
={}&\int_0^\infty \Pr\Bigl(F\Bigl(2,2(N-1),\\
&\qquad\frac{2b^2v}{1-b^2}\Bigr)
\le\frac{(N-1)x}{1-x}\Bigr)\,d\Gamma(v;N,1).
\end{split}
\end{equation}
Because the noncentral chi-square is a Poisson mixture of central
chi-squares, and a Poisson law of mean $\mu v$ mixed over
$v\sim\Gamma(N,1)$ is negative binomial, \eqref{eq:wtmix} is the
negative-binomial mixture of Betas
$\sum_m\Pr(M=m)\,\mathrm{Beta}(m+1,N-1)$, with
$\mu=b^2/(1-b^2)$; at $b^2=0$ it is Theorem~\ref{thm:null}. Inverted in
$b^2$, it is the exact MSC interval of \citet{WangTang2004}.

\section{The Exactness Boundary}\label{sec:boundary}

The two laws of Section~\ref{sec:theory} were proved from circular
complex normality of the response. By Lemma~\ref{lem:reduction},
however, the pivot depends on $z$ only through the pair $(|u|^2,W)$, so
the Gaussian assumption can be weakened. This section states the
response-side conditions under which the exact laws hold and where
they fail; Table~\ref{tab:boundary} states the two laws side by side and
records what each tolerates and what it excludes.

\begin{table*}[t]
\centering
\caption{The exactness boundary. All conditions are on the response $z$;
the laws of the two input channels are unrestricted apart from the
input-side hypothesis of the last row. $Q=(N-1)\hat b^2/(1-\hat b^2)$ is
the pivot used in
Section~\ref{sec:inference}, $a$ the realized regressor,
$u=\langle a,z\rangle/\|a\|$ and $W=\|z_\perp\|^2$.}
\label{tab:boundary}
\footnotesize
\setlength{\tabcolsep}{3pt}
\begin{tabular}{@{}p{0.14\textwidth}p{0.40\textwidth}p{0.40\textwidth}@{}}
\toprule
& Null: no coupling, $b^2=0$ & Alternative: coupling, $b^2>0$\\
\midrule
Assumption &
$z\indep a$;\quad $z/\|z\|$ uniform on the complex unit sphere of $\C^N$
and independent of $\|z\|$ &
$u\sim\CN(c\|a\|,\sigma^2)$;\quad $W\sim\Gamma(N-1,\text{rate }1/\sigma^2)$;
\quad $u\indep W$;\quad $c\neq0$ common to all $N$ segments\\
\addlinespace
Exact law &
$\hat b^2\sim\mathrm{Beta}(1,N-1)$;\quad $Q\sim F(2,2(N-1))$;\quad
$p=(1-\hat b^2)^{N-1}$ &
$Q\sim F(2,2(N-1),\lambda)$ with
$\lambda=2|c|^2\|a\|^2/\sigma^2$; equivalently, $\hat b^2$ has the
noncentral beta law with parameters $1$, $N-1$ and noncentrality $\lambda$\\
\addlinespace
Unchanged by &
any law of the inputs; any radial law of $z$, heavy tails included &
an unknown common gain, random or depending on $a$
(Cor.~\ref{cor:commonscale}); any direction of $z_\perp$
(Cor.~\ref{cor:directionfree})\\
\addlinespace
Sharpness &
for i.i.d.\ segments with a density, the assumption holds if and only if
$z_k\sim\CN(0,\sigma^2)$ (Cor.~\ref{cor:nullsharp}) &
within the spherical class, the law holds for every $c\neq0$ if and only
if $z_k-ca_k\sim\CN(0,\sigma^2)$ (Prop.~\ref{prop:sharp})\\
\midrule
\multicolumn{3}{@{}p{0.93\textwidth}@{}}{%
Outside the boundary, for both columns: segment-varying noise variance
$\sigma_k^2$ and dependent (overlapping)
segments. Further exclusions: the Haubrich estimator, which is
calibrated only asymptotically (Section~\ref{sec:haubrich}); a taper, exact only at sidelobe order
(Rem.~\ref{rem:taper}); and, for the scale-free interval of
Corollary~\ref{cor:nufree} only, input ordinal energies that are not
i.i.d.\ products of exponentials (Section~\ref{sec:input}).}\\
\bottomrule
\end{tabular}
\end{table*}

\subsection{The null side}\label{sec:nullmin}

The null therefore holds under a weaker condition: the
\emph{direction} of $z$ must be uniform, and its length is unrestricted.

\begin{proposition}[Null characterization]\label{prop:nullchar}
Suppose $z$ is independent of $a$, that $U=z/\|z\|$ is uniform on the
complex unit sphere of $\C^N$, and that $U$ is independent of $\|z\|$.
Then, conditionally on $a\neq0$,
\[
\hat b^2\sim\mathrm{Beta}(1,N-1),
\qquad
Q\sim F(2,2(N-1)),
\]
exactly, for every $a$ and for every radial law of $z$; the
$p$-value is $(1-\hat b^2)^{N-1}$.
\end{proposition}

\begin{proof}
By Lemma~\ref{lem:reduction}, $\hat b^2=|\langle\check a,U\rangle|^2$, so
the radius cancels and $\hat b^2$ depends on $z$ only through $U$, which
is uniform as under Assumption~\ref{ass:null}; Theorem~\ref{thm:null}
therefore applies.
\end{proof}

\begin{corollary}[Sharpness under independent segments]\label{cor:nullsharp}
Suppose $z_1,\dots,z_N$ are i.i.d.\ with a continuous
density $f$ on $\C$. Then the hypothesis of
Proposition~\ref{prop:nullchar} holds if and only if $f$ is the
$\CN(0,\sigma^2)$ density for some $\sigma^2>0$.
\end{corollary}

\begin{proof}
See Section~S1.6.
\end{proof}

The vanishing of the third-order cumulants, hence $b^2=0$, is
necessary but not sufficient for the null of
Proposition~\ref{prop:nullchar}:

\begin{example}[Vanishing third-order cumulants are not sufficient]
\label{ex:cumulants}
Let $z_k=e^{i\theta_k}$ with $\theta_k$ i.i.d.\ uniform on $[0,2\pi)$,
and let $a$ be any independent regressor. Every third-order cumulant of
$z$ vanishes and the population cross-bicoherence is zero. Yet at $N=2$ and
$a=(1,0)$ we have $u=z_1$ and $W=1$, so $Q\equiv1$ and
$\hat b^2\equiv1/2$, a point mass where $\mathrm{Beta}(1,1)$ is uniform
on $(0,1)$.
\end{example}

The relaxation that directional uniformity allows is to \emph{dependent}
segments of elliptical type: a common random scale shared by the $N$
segments leaves the direction uniform and cancels in
Lemma~\ref{lem:reduction}.

\subsection{The alternative side}
\label{sec:altmin}

By Lemma~\ref{lem:reduction} the pivot depends on the residual only
through $(|u|^2,W)$, so the Gaussian residual of
Assumption~\ref{ass:alt} can be replaced by any law that agrees with it
on that pair. This is the form of the alternative used below.

\begin{assumption}[Weak alternative]\label{ass:altweak}
Conditionally on $a\neq0$, with $c\in\C\setminus\{0\}$ and
$\sigma^2>0$ fixed,
\begin{enumerate}
\item[(i)] $u=\langle a,z\rangle/\|a\|\sim\CN(c\|a\|,\sigma^2)$;
\item[(ii)] $W=\|z_\perp\|^2\sim\Gamma\bigl(N-1,\text{rate }1/\sigma^2\bigr)$,
so $\E W=(N-1)\sigma^2$;
\item[(iii)] $u\indep W$.
\end{enumerate}
\end{assumption}

\begin{theorem}[Exact alternative, weak form]\label{thm:altweak}
Under Assumption~\ref{ass:altweak}, conditionally on $a\neq0$, the
pivot \eqref{eq:reduction} obeys
\begin{equation}\label{eq:ncfweak}
Q\sim F\bigl(2,\,2(N-1),\,\lambda(a)\bigr),
\qquad
\lambda(a)=\frac{2|c|^2\|a\|^2}{\sigma^2},
\end{equation}
and the confidence interval, power function, design rule and stabilizers
of Section~\ref{sec:inference} are unchanged.
\end{theorem}

\begin{proof}
Put $A=2|u|^2/\sigma^2$ and $U_2=2W/\sigma^2$. By (i) and
Lemma~\ref{lem:ncp}, $A\sim\chi'^2(2,\lambda(a))$; by (ii),
$U_2\sim\chi^2(2(N-1))$; and $A\indep U_2$ by (iii). Lemma~\ref{lem:reduction}
gives $Q=(N-1)|u|^2/W=(A/2)/(U_2/(2(N-1)))$, the definition of
$F(2,2(N-1),\lambda(a))$.
\end{proof}

\begin{corollary}[Unknown response gain]\label{cor:commonscale}
Let $z=\lambda z_0$ with $\lambda\neq0$ deterministic or random, the
same for all $N$ segments and allowed to depend on the regressors, and
suppose $z_0$ satisfies Assumption~\ref{ass:altweak}. Then $Q$ obeys
\eqref{eq:ncfweak}, because the multiplier cancels pathwise in
numerator and denominator. An unknown gain therefore leaves the law
unchanged.
\end{corollary}

\begin{corollary}[The residual direction is free]\label{cor:directionfree}
Assumption~\ref{ass:altweak} constrains $z$ through $(|u|^2,W)$ only.
For instance, let $v\in a^{\perp}$ be a fixed unit vector,
$W\sim\Gamma(N-1,\text{rate }1/\sigma^2)$ and
$u\sim\CN(c\|a\|,\sigma^2)$ independent of $W$, and set
$z=u\check a+\sqrt W\,v$: the law is neither circular nor Gaussian, yet
$Q\sim F(2,2(N-1),\lambda(a))$ exactly.
\end{corollary}

\subsection{Sharpness within the spherical class}

Within the class of residuals with a
uniform direction, the condition is also necessary.

\begin{proposition}[Sharpness within the spherical class]\label{prop:sharp}
Let $z=ca+e$ with $a\neq0$ and $e=RU$, where $U$ is uniform on the
complex unit sphere of $\C^N$ and independent of $R\ge0$, and put
$\sigma^2=\E\|e\|^2/N\in(0,\infty)$. If $Q$ follows
$F\bigl(2,2(N-1),2|c|^2\|a\|^2/\sigma^2\bigr)$ exactly for every
$c\neq0$, then $\|e\|^2/\sigma^2\sim\Gamma(N,1)$: the residual is circular
complex Gaussian.
\end{proposition}

\begin{proof}
Conditioning on $U$ reduces $Q$ to a function of $R$ and
$\langle\check a,U\rangle$. Letting $|c|\to\infty$ identifies the law
of $\|e\|^2(1-V)$ as $\sigma^2\Gamma(N-1,1)$; since
$1-V\sim\mathrm{Beta}(N-1,1)$ is independent of $R$, Mellin division
identifies the law of $\|e\|^2$. Details are in Section~S1.4.
\end{proof}

\subsection{Tapers}

\begin{remark}\label{rem:taper}
The results above are exact for the rectangular window. A taper $w$
replaces $z_k$ by $(\sum_tw_t^2)^{-1/2}\sum_tw_tZ_{k,t}e^{-2\pi if_3t/F_s}$, still complex
Gaussian and independent of $a$, but no longer exactly circular: for a
white series $Z$,
$\E[z_k^2]/\E|z_k|^2=\sum_tw_t^2e^{-4\pi if_3t/F_s}/\sum_tw_t^2$ in
place of $0$. For the symmetric Hann taper with $L=256$,
$f_3=77F_s/256$, the modulus of this ratio is $9.8\times10^{-11}$, so the
ellipticity
introduced by a taper is at sidelobe level. It does not correlate $z_k$ with
the regressors across segments, so for the \emph{cross} estimator the
conditioning argument still applies; the law, however, still requires a
uniform direction, which the ellipticity above breaks, so the cross form
is also exact only up to the same sidelobe order. For the auto form of
Section~\ref{sec:inference} the ordinates at $f_1,f_2,f_3$ come from the
same series, and a taper correlates $z_k$ with $a_k$ through spectral
leakage within each segment; there the exactness holds only up to the same
sidelobe order.
\end{remark}

\section{Exact Inference: Intervals, Power, and Design}\label{sec:inference}

\subsection{Confidence interval by inversion}

Let $q_{\mathrm{obs}}$ be the observed value of the pivot $Q$ and,
for $u\in[0,1)$, let $P_u$ denote the law
of $F\bigl(2,2(N-1),2u\|a\|^2/\bigl((1-u)\nu\bigr)\bigr)$, with
distribution function $F_u$; here $\|a\|^2$ is the realized regressor
energy and $\nu>0$ is the supplied input scale (an estimate of the true
scale $\nu_a$; a spectral moment, distinct from the effective degrees of
freedom $2N$), so that $P_u$ is
the law of $Q$ under the parameters with
$b^2_\nu=\tau\nu/(1+\tau\nu)=u$ (Remark~\ref{rem:citarget}). The
equal-tailed $(1-\alpha)$ confidence set for $b^2_\nu$ is the set of $u$
whose law puts $q_{\mathrm{obs}}$ in the central $(1-\alpha)$ region:
\begin{equation}\label{eq:ci}
\mathrm{CI}=\Bigl\{u\in(0,1):\;\frac{\alpha}{2}\le F_u(q_{\mathrm{obs}})\le1-\frac{\alpha}{2}\Bigr\},
\end{equation}

Replacing the realized $\|a\|^2$ in the noncentrality by its plug-in
value $N\nu$ gives the \emph{plug-in} family $F(2,2(N-1),2Nu/(1-u))$; that
substitution is the approximation whose coverage loss is quantified in
Remark~\ref{rem:citarget} and measured as T7 in
Section~\ref{sec:sim}. A second option treats the realized energy
exactly: under the input ordinal-energy condition of
Corollary~\ref{cor:nufree} that corollary mixes over its law and is
exact. Inverting a noncentral-$F$ pivot for a coefficient of
determination is standard in
psychometrics \citep{KelleyMaxwell2003}.
The two endpoints are obtained separately. The noncentrality is
increasing in $u$, so the laws $P_u$ shift to the right and
$F_u(q_{\mathrm{obs}})$ decreases in $u$; the set \eqref{eq:ci} is
therefore an interval $[u_-,u_+]$, with $u_+$ the root of the
\emph{lower}-tail equation $F_{u_+}(q_{\mathrm{obs}})=\alpha/2$ and
$u_-$ the root of the \emph{upper}-tail equation
$P_{u_-}(Q\ge q_{\mathrm{obs}})=\alpha/2$. Both are one-dimensional
monotone root-finds on $(0,1)$, solved by bisection with a standard
noncentral-$F$ distribution function. The upper equation has a root exactly
when $q_{\mathrm{obs}}$ exceeds the $1-\alpha/2$ quantile of $P_0$, the
central $F(2,2(N-1))$; otherwise that constraint is vacuous and $u_-=0$. The
lower equation has a root unless $q_{\mathrm{obs}}$ falls below the
$\alpha/2$ quantile of the central law, in which case the set
\eqref{eq:ci} is empty (the test rejects at level $\alpha$).

\begin{algorithm}[t]
\caption{Exact conditional confidence interval for the cross-bicoherence}
\label{alg:ci}
\begin{algorithmic}[1]
\Require $\{(\tilde X_k(f_1),\tilde Y_k(f_2),\tilde Z_k(f_3))\}_{k=1}^{N}$,
the supplied scale $\nu$ (an estimate of $\nu_a=\E|a_k|^2$), and level
$1-\alpha$
\State $a_k\gets\tilde X_k(f_1)\tilde Y_k(f_2)$,\quad
$z_k\gets\tilde Z_k(f_3)$ for $k=1,\dots,N$
\State $\hat b^2\gets|\sum_k\bar a_kz_k|^2/
\bigl(\sum_k|a_k|^2\sum_k|z_k|^2\bigr)$;\quad
$q_{\mathrm{obs}}\gets(N-1)\hat b^2/(1-\hat b^2)$
\State \textbf{if} a test is wanted \textbf{then return}
$p=(1-\hat b^2)^{N-1}$
\State solve $F_u(q_{\mathrm{obs}})=\alpha/2$ for $u=u_+$ by bisection
on $(0,1)$, with $F_u$ the noncentral-$F$ distribution function
\State solve $P_u(Q\ge q_{\mathrm{obs}})=\alpha/2$ for $u=u_-$; set
$u_-=0$ if $P_0(Q\ge q_{\mathrm{obs}})\ge\alpha/2$
\State \textbf{return} $[u_-,u_+]$
\end{algorithmic}
\end{algorithm}

Algorithm~\ref{alg:ci} states the procedure. The object it returns is a
set of values of $b^2_\nu$, not of $Q$: $Q$ enters only as the pivot, and
when $\nu$ is estimated in place of $\nu_a$ the exactness target is
$b^2_{\hat\nu}$ (Remark~\ref{rem:citarget}). The scale
$\nu_a=\E|a_k|^2$ can be estimated from the product of the two marginal
average periodograms, $\bar S_X(f_1)\bar S_Y(f_2)$, pooled over
neighbouring bins where the spectrum varies slowly, or from the
average of the products $\|a\|^2/N$; the two estimate the same
quantity when $\E|a_k|^2=\E|\tilde X_k(f_1)|^2\,\E|\tilde Y_k(f_2)|^2$, as
for independent input ordinates, and the former then has the smaller
variance ($2/M$ against $3$ in units of $1/N$ for white Gaussian inputs
and $M$ bins per factor, each averaged over the $N$ windows).

\begin{remark}[What the interval is exact for]\label{rem:citarget}
With $\|a\|^2$ realized, $Q$ is exactly $F(2,2(N-1),2\tau\|a\|^2)$; since $\|a\|^2$ is
observed, this is a pivot family for $\tau$, and inversion gives exact
equal-tailed coverage for $\tau$ for every realization of the regressors
and for any input law. That is the primary statement: it needs neither
a scale nor a model for the input. The population value is
$b^2=\tau\nu_a/(1+\tau\nu_a)$, so for a
supplied $\nu>0$ the map $\tau\mapsto b^2_\nu=\tau\nu/(1+\tau\nu)$
carries the $\tau$-interval to an exact interval for $b^2_\nu$, equal to
$b^2$ if and only if $\nu=\nu_a$; the test $(1-\hat b^2)^{N-1}$ needs
neither. Two distinct effects follow.
First, an \emph{estimated} $\nu$ changes the target: the interval is
exact for $b^2_{\hat\nu}$, which differs from $b^2$ by
$b^2(1-b^2)\varepsilon$ for a relative error $\varepsilon$ in $\hat\nu$.
Pooling $M$ bins per factor, each averaged over the $N$ windows, gives
$\varepsilon$ a standard deviation of about $\sqrt{2/(MN)}$ for white
Gaussian inputs. The interval narrows at the same rate, so in units of
the pivot standard deviation the shift does not vanish as $N$ grows: by
the computation below with $\sqrt{\Var(|a_k|^2)}/\nu_a$ replaced by
$\sqrt{2/M}$, it is $b\sqrt{2/M}/\sqrt{2-b^2}$ ($1.15$ at $b^2=0.8$ with
$M=1$). Pooling controls it but does not remove it, and spectral
variation across the pooled bins biases $\hat\nu$ against it.
Second, the plug-in \eqref{eq:plugin} is a larger error of a different
kind: it replaces the \emph{realized} energy in the noncentrality rather
than the population scale, and with
$\hat\lambda-\lambda=-(2|c|^2/\sigma^2)(\|a\|^2-N\nu_a)$, of order
$N^{-1/2}$ relative to $\lambda$ but $\sqrt N$ absolutely, the induced
shift of the pivot, $(\hat\lambda-\lambda)/2$ to leading order, has
standard deviation
$b\sqrt{\Var(|a_k|^2)}/\bigl(\nu_a\sqrt{2-b^2}\bigr)$ in units of the
pivot standard deviation, which does not vanish as $N$ grows. The plug-in interval
thus has an $O(1)$ coverage error increasing with $b^2$, whereas the
conditional interval is nominal in every cell. The scale is therefore
taken from the marginal spectra or from theory and pooled across
bins, rather than from the realized window energy. When the input
ordinal energies obey the law of Corollary~\ref{cor:nufree} neither
error arises: that corollary integrates over the exact law of the
realized energy and is exact for $b^2$ with no scale supplied.
\end{remark}

\begin{corollary}[A scale-free interval for cross-bicoherence]\label{cor:nufree}
Suppose the response follows the model of Theorem~\ref{thm:alt} and that,
for each $k$, the normalized squared moduli $|X_k(f_1)|^2/\nu_X$ and
$|Y_k(f_2)|^2/\nu_Y$ are independent $\mathrm{Exp}(1)$ and i.i.d.\ over
$k$, with $\nu_X=\E|X_k(f_1)|^2>0$, $\nu_Y=\E|Y_k(f_2)|^2>0$ and
$\nu_a=\nu_X\nu_Y$; independent circular complex Gaussian ordinates are
the leading case, and only their moduli are used. Put
\begin{equation}\label{eq:xi}
\xi=\frac{\|a\|^2}{N\,\E|a_k|^2}=\frac1N\sum_{k=1}^NU_kV_k,
\qquad U_k,V_k\stackrel{\text{iid}}{\sim}\mathrm{Exp}(1).
\end{equation}
Then the law of $\xi$, the realized-to-expected regressor-energy ratio,
depends on $N$ only; it is free of $\E|a_k|^2$, of the two spectra and
of their colouring. Conditionally on $a$,
\begin{equation}\label{eq:ncfxi}
Q\sim F\Bigl(2,\,2(N-1),\,\frac{2Nb^2\xi}{1-b^2}\Bigr).
\end{equation}
Consequently the marginal law of $Q$ depends on the parameters only
through $b^2$; denote it by $F^{\mathrm{sf}}_u$ at $b^2=u$. The set
\begin{equation}\label{eq:cisf}
\mathrm{CI}_{\mathrm{sf}}
=\Bigl\{u\in(0,1):\;\frac{\alpha}{2}\le F^{\mathrm{sf}}_u(q_{\mathrm{obs}})
\le1-\frac{\alpha}{2}\Bigr\}
\end{equation}
is an interval and an exact equal-tailed $(1-\alpha)$ confidence interval
for $b^2$: no value of $\nu$ is supplied or estimated.
\end{corollary}

\begin{proof}
By Theorem~\ref{thm:alt}, $Q\mid a\sim F(2,2(N-1),2\tau\|a\|^2)$ with
$\tau=b^2/(\nu_a(1-b^2))$ and $\nu_a=\E|a_k|^2=\nu_X\nu_Y$; substituting
$\|a\|^2=N\nu_a\xi$ gives \eqref{eq:ncfxi}. The hypothesis gives
$|a_k|^2/\nu_a=U_kV_k$ with $U_k=|X_k(f_1)|^2/\nu_X$ and
$V_k=|Y_k(f_2)|^2/\nu_Y$ independent $\mathrm{Exp}(1)$ and i.i.d.\ over
$k$; the phases, the joint law across the two channels beyond the
independence of the two ordinates, and the shape of the spectra never
enter. A noncentral $F$ law is
stochastically increasing in its noncentrality, hence in $u$, so
$F^{\mathrm{sf}}_u(q)$ is strictly decreasing in $u$ and
\eqref{eq:cisf} is an interval.
\end{proof}

\begin{remark}[The energy law of the scale-free interval]\label{rem:nufree}
The law of $\xi$ in \eqref{eq:xi} is elementary: $\E \xi=1$ and
$\Var(\xi)=3/N$ (the $\varkappa=3$ of Section~S1.5, this time as the
relative variance of the energy), while $U_kV_k$ has
density $2K_0(2\sqrt t)$ \citep{DLMF}, so \eqref{eq:cisf} requires one
tabulation of that law per $N$ and one one-dimensional average per
candidate $u$. The central $95\%$ range of $\xi$ is $[0.39,2.05]$ at
$N=16$. More generally, any assumed law for $|a_k|^2/\nu_a$ may
replace $\mathrm{Exp}\times\mathrm{Exp}$ in \eqref{eq:xi}, and the
construction is then exact relative to that assumption.
\end{remark}

Applying \eqref{eq:est} to
\begin{equation}\label{eq:autocoh}
a_k=\tilde X_k(f_1)\tilde X_k(f_2),\qquad z_k=\tilde X_k(f_3)
\end{equation}
gives the auto-bicoherence. The three frequencies are distinct and
non-degenerate, so under white Gaussian inputs $z_k$ is independent of the
pair $(\tilde X_k(f_1),\tilde X_k(f_2))$, hence of $a_k$, and i.i.d.\ over
$k$; Theorems~\ref{thm:null} and~\ref{thm:alt} and the interval machinery
therefore apply unchanged. The simulations use this form.

\subsection{Power and design}

For the simple null $b^2=0$ against $b^2=b_0^2>0$, with critical
value $q_\alpha$ the upper $\alpha$ point of the central
$F(2,2(N-1))$,
\begin{equation}\label{eq:power}
\mathrm{Power}(N,b_0^2,\alpha)
=\Pr_{\lambda=2Nb_0^2/(1-b_0^2)}\bigl(Q>q_\alpha\bigr),
\end{equation}
evaluated by the noncentral-$F$ distribution function. There is no
simulation and no approximation beyond the plug-in noncentrality:
\eqref{eq:power} is the power at the plug-in energy $\|a\|^2=N\nu_a$. With
the realized energy in place of $N\nu_a$ the same expression is the exact
conditional power of the test $p=(1-\hat b^2)^{N-1}<\alpha$. Under the
input energy law of Corollary~\ref{cor:nufree} the realized energy is
$N\nu_a\xi$ with $\xi$ as in \eqref{eq:xi}, and the unconditional power
is the average of the conditional power over $\xi$:
\begin{equation}\label{eq:powerxi}
\mathrm{Power}_\xi(N,b_0^2,\alpha)
=\E_\xi\Pr_{\lambda=2Nb_0^2\xi/(1-b_0^2)}\bigl(Q>q_\alpha\bigr).
\end{equation}
This is the power of the test for the product regressor. The
law of $N\xi$ is the $N$-fold convolution of the law of $U_kV_k$, whose
distribution function is $1-2\sqrt t\,K_1(2\sqrt t)$ (Section~S1.5).
Here \eqref{eq:powerxi} is evaluated by assigning that law to a grid of
step $0.005$ and convolving by the fast Fourier transform; halving the
step changes the result by less than $10^{-5}$, and a Monte Carlo
average over $2\times10^5$ draws of $\xi$ agrees to within $10^{-3}$.
The plug-in \eqref{eq:power} is exact when the realized energy equals
$N\nu_a$, as for input ordinates of constant modulus.

\begin{figure*}[t]
\centering
\includegraphics[width=\textwidth]{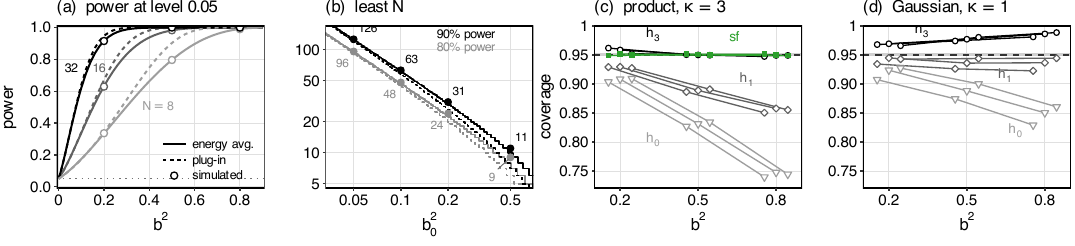}
\caption{Power, design and the stabilizer intervals (T3, $K=30{,}000$ per
cell). (a) Power at $\alpha=0.05$ on the product regressor at $N=8,16,32$
(light to dark): energy average \eqref{eq:powerxi} (solid), plug-in
\eqref{eq:power} (dashed) and the T3 rejection rate (circles). (b) Least
$N$ for power $0.8$ and $0.9$; the labels are the values of
\eqref{eq:powerxi} in Table~S2-5. (c) Coverage of the nominal $95\%$
intervals from $h_0$, $h_1$, $h_3$ \eqref{eq:hk} and of sf on the product
regressor ($\varkappa=3$) and (d) of those from $h_0$, $h_1$, $h_3$ on the
complex Gaussian regressor of T2 ($\varkappa=1$); $N=8,16,32$ from left to
right, band: nominal $\pm2$ standard errors.}
\label{fig:design}
\end{figure*}

Given a significance level $\alpha$, a target power $1-\beta$ and a
coupling strength $b_0^2$, the design problem is to find the smallest
number of independent segments $N$ whose power is at least $1-\beta$.
This is the same question as the classical
sample-size planning for the squared multiple correlation of a real
regression \citep{MendozaStafford2001}, applied here to the complex,
no-intercept, one-predictor setting.
The power \eqref{eq:power} is increasing in $N$ for $N\le200$ at
$\alpha=0.05$ and $b_0^2\in\{0.01,0.05,0.1,0.2,0.5,0.8,0.95\}$ (checked
numerically). The noncentrality grows linearly in $N$ and the critical
value decreases, but the denominator degrees of freedom $2(N-1)$ grow as
well, and at a fixed noncentrality and critical value their effect has no
fixed sign, so the first two trends alone do not establish the
monotonicity. The power
\eqref{eq:powerxi} is also increasing in $N$ for $N\le150$ at each
$b_0^2$ of Table~S2-5 (checked numerically). The search is
therefore a monotone one-dimensional scan.
Fig.~\ref{fig:design}(b) gives the answer at $\alpha=0.05$ for powers
$0.8$ and $0.9$ from both. At the $N$ given by \eqref{eq:power}, the
power \eqref{eq:powerxi} is $0.73$--$0.79$ for the target $0.8$ and
$0.80$--$0.89$ for the target $0.9$; \eqref{eq:powerxi} requires $2$ to
$4$ more segments, from $2\%$--$3\%$ more at $b_0^2=0.05$ to $29\%$--$38\%$
more at $b_0^2=0.5$. For the product regressor the design therefore uses
\eqref{eq:powerxi}.

\subsection{Variance and variance-stabilizing transforms}

Fix $b^2\in(0,1)$ and let $N\to\infty$ \emph{at the plug-in energy}
$\|a\|^2=N\nu_a$, so that $\lambda=2Nb^2/(1-b^2)\to\infty$. With
$m=N-1$, $A=\lambda W$, $U_2=2mV$ and $\hat b^2=W/(W+rV)$, where
$r=2m/\lambda=\frac{N-1}{N}\frac{1-b^2}{b^2}\to(1-b^2)/b^2$, the delta
method at $(W,V)=(1,1)$ gives
\begin{equation}\label{eq:var}
\Var(\hat b^2)=\frac{b^2(1-b^2)^2(2-b^2)}{N}+o(N^{-1}).
\end{equation}
As $b^2\to0$ the variance vanishes like
$2b^2/N$, which does not reproduce the exact null variance
$(N-1)/(N^2(N+1))\approx1/N^2$: the limit is not uniform down
to the boundary, and the null law is strongly right-skewed.

Averaging over the realized energy changes the coefficient. Write
$\varkappa=\Var(|a_k|^2)/\nu_a^2$, so that
$\Var(\|a\|^2)=\varkappa N\nu_a^2$; the relative fluctuation of $\|a\|^2$ is
then of order $N^{-1/2}$, which does not vanish on the $O(N^{-1})$ scale
of the coefficient, and the averaged leading term is
\begin{equation}\label{eq:varmix}
\Var(\hat b^2)=\frac{b^2(1-b^2)^2(2-b^2+\varkappa b^2)}{N}+o(N^{-1}).
\end{equation}
For the product regressor $\varkappa=\Var(|a_k|^2)/\nu_a^2=3$, and
\eqref{eq:varmix} reads $2b^2(1-b^2)^2(1+b^2)/N$; for a complex Gaussian
regressor $\varkappa=1$, the case evaluated in Section~S2.1, it reads
$2b^2(1-b^2)^2/N$. The mixing increases the variance by the factor
$2(1+b^2)/(2-b^2)$, which is $1.33$, $2$ and $3$ at $b^2=0.2,0.5,0.8$;
the interval is therefore built from the exact conditional law \eqref{eq:ncf} rather
than from an expansion.

Both \eqref{eq:var} and \eqref{eq:varmix} are
$u(1-u)^2\bigl(2+(\varkappa-1)u\bigr)/N$ at $u=b^2$, with $\varkappa=0$
for \eqref{eq:var}, so the transform
\begin{equation}\label{eq:hk}
h_\varkappa(u)=\frac{2}{\sqrt{\varkappa+1}}\,
\tanh^{-1}\sqrt{\frac{(\varkappa+1)\,u}{2+(\varkappa-1)u}},
\end{equation}
with $h_\varkappa'(u)=1/\bigl((1-u)\sqrt{u(2+(\varkappa-1)u)}\bigr)$, gives
$\Var\bigl(h_\varkappa(\hat b^2)\bigr)\approx1/N$. Its members include
the fixed-energy $h_0(u)=\ln\bigl((1+\sqrt{2u-u^2})/(1-u)\bigr)$;
$h_1(u)=\sqrt2\tanh^{-1}\sqrt u$, $\sqrt2$ times the classical stabilizer
$\tanh^{-1}|\hat R|$ of the sample coherence
\citep{Brillinger2001}; and, for the product regressor
under the law of Corollary~\ref{cor:nufree},
$h_3(u)=\tanh^{-1}\sqrt{2u/(1+u)}$, with
$h_3^{-1}(t)=\tanh^2t/(2-\tanh^2t)$. The interval
$h_\varkappa^{-1}\bigl(h_\varkappa(\hat b^2)\pm z_{1-\alpha/2}/\sqrt N\bigr)$
needs neither $\nu$ nor a root-find. With $h_3$ it approximates
\eqref{eq:cisf} in closed form, though not exactly, and needs the same
input law. No member
stabilizes the null, where $\Var\bigl(h_\varkappa(\hat b^2)\bigr)\approx
(2-\pi/2)/N$, so the test uses the exact $p$-value.

\section{Simulation Results}\label{sec:sim}

\subsection{Design of the experiments}

All experiments were run in R 4.5.3 (base R only). Table~S2-1 lists the
model, grid, replicate count and seed of each experiment; the models are
described here. T1 and T2 work at the ordinate level: T1 with a complex
Gaussian regressor $a_k$ and a response independent of it, T2 with the
conditional model $z_k=ca_k+e_k$, and they test the null law and the
conditional alternative. T3, T4, T6, T7 and T8 use the product regressor of
the estimator of Section~\ref{sec:inference},
\begin{equation}\label{eq:t6signal}
a_k=u_kv_k,\qquad z_k=\theta a_k+w_k,
\end{equation}
with $u_k,v_k,w_k$ i.i.d.\ $\CN(0,1)$ and $|\theta|^2=b^2/(1-b^2)$,
whose population cross-bicoherence is exactly $b^2$; T4 replaces $w_k$
by non-Gaussian noise. All but T5 draw the ordinates directly, so the
segment length $L$ does not enter them. T5 generates the three series,
cuts each into $N=128$ non-overlapping segments of $L=256$ points and
takes the ordinates at $f_1=26F_s/L$, $f_2=51F_s/L$ and $f_3=f_1+f_2$, so
colour, marginal shape, tapering and overlap enter there. T3 measures the power of the null test
and the stabilizers, T4 the response-side hypothesis of the test and the
interval, T6 the input-side hypothesis of the scale-free
interval, T7 the estimator and eight intervals, and T8 the transfer of
the classical exact confidence interval of coherence. The numerical
tables for T1--T8 are in Sections S2.4--S2.11; the figures are here.

\subsection{Exactness of the null and the alternative}

\begin{figure*}[t]
\centering
\includegraphics[width=\textwidth]{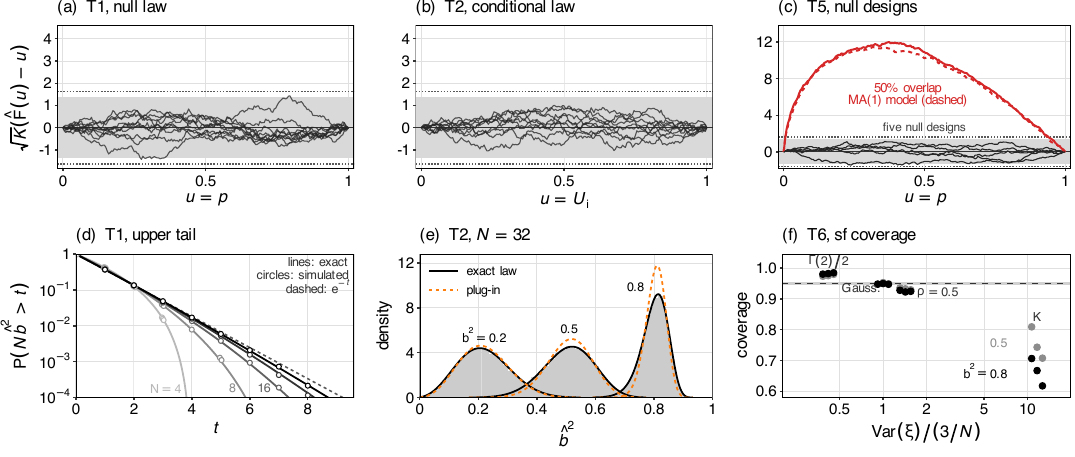}
\caption{(a)--(c) Empirical cumulative distribution function (ECDF) deviation $\sqrt K(\hat F(u)-u)$ of the null
$p$-values or the row-exact probability integral transform (PIT) $U_i$; the $95\%$ (grey) and $99\%$
(dotted) KS bands are $\pm1.36$ and $\pm1.63$ for every $K$. (a) T1,
five $N$, random and fixed regressor; (b) T2, nine $(N,b^2)$ cells;
(c) T5, five null designs, the $50\%$ overlap run and its first-order moving-average (MA(1)) model of
Section~S2.2 (dashed), on a wider vertical scale. (d) T1: upper tail of $N\hat b^2$ with random
regressors, simulated (circles), exact $(1-t/N)^{N-1}$ for $N=4,\dots,64$
(light to dark) and the limit $e^{-t}$ (dashed). (e) T2: histograms of
$\hat b^2$ at $N=32$ with the unconditional law \eqref{eq:wtmix} and the
noncentral-$F$ law with the plug-in noncentrality \eqref{eq:plugin}.
(f) T6: coverage of sf at $b^2=0.5$ (grey) and $0.8$ (black),
$N=8,16,32$ left to right; band: nominal $\pm2$ standard errors.}
\label{fig:exact}
\end{figure*}

\emph{T1.} The ordinates are drawn directly, $a_k$ and $z_k$
i.i.d.\ $\CN(0,1)$ and independent of each other, so $b^2=0$; five sample
sizes and $K=200{,}000$ replicates per $N$, once with this random
regressor and once with the fixed regressor $a=(1,0,\dots,0)$. The Kolmogorov--Smirnov (KS) tests of the null
$p$-values give no $p$-value below $0.01$ (Fig.~\ref{fig:exact}(a)), and
those of $Q$ give identical ones. The
Cram\'er--von Mises statistics for $\mathrm{Beta}(1,N-1)$ stay below the
$5\%$ critical value at every $N$, and the moments are within Monte
Carlo error of the exact values (Table~S2-2). The simulated upper tail of
$N\hat b^2$ follows the exact $(1-t/N)^{N-1}$ down to about $10^{-4}$;
at small $N$ the limit $e^{-t}$ overstates it, by a factor of $2.3$ at
$N=8$, $t=4$ (Fig.~\ref{fig:exact}(d)). The random-regressor and
fixed-regressor runs are statistically indistinguishable.

\emph{T2.} The model is $z_k=ca_k+e_k$ with complex Gaussian $a$,
$b^2\in\{0.2,0.5,0.8\}$, $N\in\{8,16,32\}$ and $K=30{,}000$ per cell.
Each replicate $i$ is transformed by its row-exact law,
$U_i=F_{Q}(Q_i;2,2(N-1),2|c|^2\|a_i\|^2/\sigma^2)$, and the $U_i$ are
tested for uniformity. The nine KS $p$-values are $0.16$--$0.57$
(Fig.~\ref{fig:exact}(b)), and a fixed-regressor run with $200{,}000$
draws gives $0.210$ (Table~S2-3). Unconditionally, the histograms of $\hat b^2$ at $N=32$
follow the law \eqref{eq:wtmix} of a complex Gaussian regressor; the
noncentral-$F$ law with the plug-in noncentrality \eqref{eq:plugin} is
narrower, most visibly at $b^2=0.8$ (Fig.~\ref{fig:exact}(e)).

\subsection{Power and robustness}

\emph{T3.} On the product regressor \eqref{eq:t6signal}, with
$K=30{,}000$ replicates per cell, the empirical rejection rate of
$p=(1-\hat b^2)^{N-1}<0.05$ follows the energy average
\eqref{eq:powerxi} rather than the plug-in value of \eqref{eq:power}
(Fig.~\ref{fig:design}(a)). The difference is
largest at $N=8$, $b_0^2=0.5$, where the plug-in value is $0.903$
against an empirical $0.796$, the exact average being $0.797$. The
$95\%$ intervals from $h_0$ and $h_1$ \eqref{eq:hk} cover
$0.74$--$0.91$ and $0.85$--$0.93$, lowest at $b^2=0.8$; that from $h_3$ covers $0.947$--$0.962$, against $0.949$--$0.952$ for the
scale-free interval on the same draws, at $0.96$--$1.00$ times its mean
width (Fig.~\ref{fig:design}(c), Table~S2-4). On the complex Gaussian
regressor of T2 the roles reverse: $h_1$ covers $0.923$--$0.945$, and
$h_3$ covers $0.966$--$0.989$, above nominal (Fig.~\ref{fig:design}(d)).

\begin{figure}[t]
\centering
\includegraphics{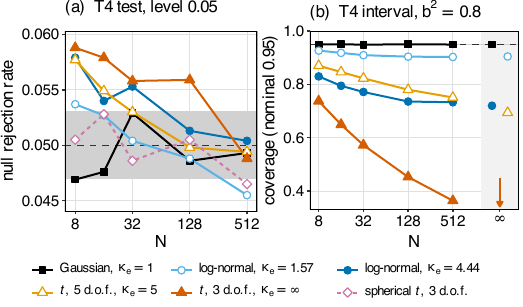}
\caption{T4: the test and the conditional interval under circular,
non-Gaussian response noise ($K=20{,}000$ per cell; band: nominal
$\pm2$ Monte Carlo standard errors). (a) Null rejection rate at level
$0.05$. (b) Coverage of the nominal $95\%$ interval \eqref{eq:ci} with
the true $\nu$ at $b^2=0.8$; at $N=\infty$ (shaded) the predicted
large-$N$ limit (Table~S2-6), which is $0$ for $t$ with $3$ degrees of
freedom (arrow). The spherical law is omitted from (b); Table~S2-6 gives
its coverage of $b^2$ (Section~S2.7).}
\label{fig:response}
\end{figure}

\emph{T4.} The response noise $e_k=s_kg_k$ is circular and independent
of the regressor but not Gaussian: the scale $s_k$ is i.i.d.\ over the
windows, log-normal or such that $e_k$ is complex $t$ with $5$ or $3$
degrees of freedom, or one scale is shared by all windows of a record
(spherical $t$), with $N$ from $8$ to $512$ (Table~S2-6). The laws
differ in the dispersion $\varkappa_e=\E|e_k|^4/(\E|e_k|^2)^2-1$ of the
noise energy, equal to $1$ for a circular Gaussian. The null rejection
rate at $0.05$ is $0.046$--$0.058$ for the laws with a finite fourth
moment and $0.049$--$0.059$ for $t$ with $3$ degrees of freedom,
approaching $0.05$ as $N$ grows, and $0.047$--$0.053$ for the spherical
law (Fig.~\ref{fig:response}(a)). The coverage of the interval falls
with $b^2$ and does not recover as $N$ grows. At $b^2=0.8$ and $N=512$
the two log-normal laws ($\varkappa_e=1.57$ and $4.44$) cover $0.903$
and $0.733$, the $t$ law with $5$ degrees of freedom ($\varkappa_e=5$)
covers $0.751$, and that with $3$ degrees of freedom ($\varkappa_e$
infinite) $0.364$ (Fig.~\ref{fig:response}(b)).

\emph{T5.} Table~S2-7 reports the rejection rates under the null; the
design is in the caption. The autoregressive (AR) rows vary the inputs
and the response together, each series being one AR process with
Gaussian innovations cut into segments; in the Laplace rows each
ordinate is a sum of $L$ i.i.d.\ Laplace variates. All five null rates,
with or without taper, lie within about two Monte Carlo standard errors
of nominal
(Fig.~\ref{fig:exact}(c)).

With $50\%$ overlap (255 windows, step $L/2=128$) the rejection rate is
$0.0918$ against nominal $0.05$, with $\E[\hat b^2]=0.00493$, against
$1/255=0.00392$ under independence, so
$N_{\mathrm{eff}}=202.9\approx0.80\times255$. The mechanism is in
Section~S2.2.

\emph{T6.} Table~S2-8 reports the coverage of the scale-free interval
at $N=8,16,32$ when the input ordinates violate the hypothesis of
Corollary~\ref{cor:nufree} while the response model is unchanged, with
the conditional interval \eqref{eq:ci} with the true $\nu$ as a control,
and the energy variance $\Var(\xi)/(3/N)$ of each input law relative to
the tabulated one. The last row differs from the first in nothing but a
correlation $\rho=0.5$ between the Gaussian ordinates $\tilde X_k(f_1)$
and $\tilde Y_k(f_2)$; there $b^2=\tau\nu_a/(1+\tau\nu_a)$ with
$\nu_a=1+\rho^2$, and $b^2_{\mathrm H}$ \eqref{eq:b2pop} is $(1+\rho^2)b^2$. The control
covers $0.946$--$0.953$ in every cell. With moduli lighter than
exponential ($\Var(\xi)/(3/N)=0.42$) the scale-free interval over-covers
by $2.3$--$3.5$ points, with the compound-Gaussian law ($11.7$) it
under-covers by $14$--$33$ points, more at larger $N$, and with the
correlated ordinates ($1.43$) it falls $1.5$--$2.8$ points below nominal
(Fig.~\ref{fig:exact}(f)).

\subsection{Interval comparison}

\emph{T7.} The experiment uses
$K=10{,}000$ replicates per cell, $N\in\{8,16,32\}$,
$b^2\in\{0,0.2,0.5,0.8\}$ and $B=1000$ bootstrap resamples. The
Haubrich product form \eqref{eq:haubrich} and the coherence-type auto form \eqref{eq:autocoh} are computed on the
\emph{same} windows. Eight $95\%$ intervals are compared: exact-$F$, the
inversion \eqref{eq:ci} of the coherence-type estimator with the
noncentrality conditioned on the realized regressor energy, with the
true $\nu$ and, as exact-$F(\hat\nu,M)$, with $\nu$ estimated as in
Algorithm~\ref{alg:ci} from the marginal average periodograms pooled
over $M=1$, $10$ or $100$ bins per factor; exact-$F_p$,
the same with the plug-in noncentrality $2Nb^2/(1-b^2)$; sf, the
scale-free interval of Corollary~\ref{cor:nufree}, which mixes the
conditional law over the tabulated law of $\xi=\|a\|^2/(N\nu_a)$ and uses
no $\nu$; Haubrich, the large-$N$ $\chi'^2$ limit applied to
the coherence-type pivot; Wald, from \eqref{eq:var}; $a\chi^2$, the
scaled-$\chi^2$ law of \citet[eqs.~(6)--(8)]{ElgarSebert1989} for the
coherence-type estimator, $\hat b^2\sim a\chi^2(\nu)$ with
$\nu=Nb^2/(1-b^2)^3$ and $a=(1-b^2)^3/N$ at $2N$ degrees of freedom,
inverted in $b^2$ with equal tails; prod-$\chi'^2$, the large-$N$
$\chi'^2$ limit of the product form \eqref{eq:haubrich}; and the
percentile bootstrap of the product form. Definitions are in
Section~S2.10. The $b^2=0$ cell is excluded from
the coverage table because the parameter lies on the boundary.

\begin{figure*}[t]
\centering
\includegraphics[width=\textwidth]{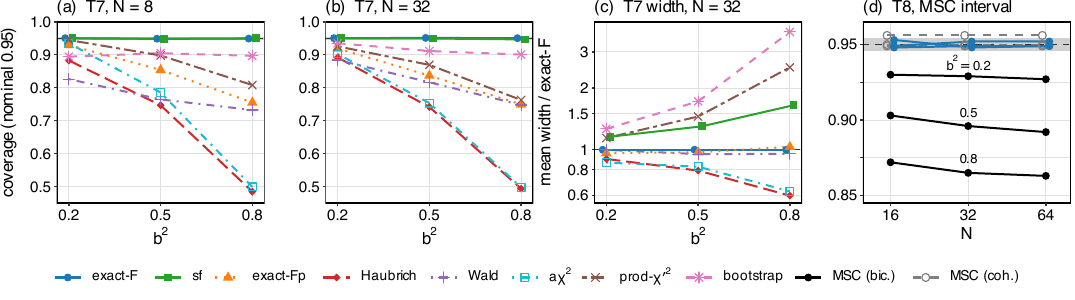}
\caption{Coverage and width of the eight nominal $95\%$ intervals of T7,
and the transfer of the MSC interval (T8)
($K=10{,}000$ per cell, Monte Carlo standard error $0.0022$; the grey band
spans $\pm2$ standard errors about nominal). (a) Coverage at $N=8$ and
(b) at $N=32$; (c) mean interval width at $N=32$ relative to exact-$F$, on
a log scale. exact-$F$ is shown with the true $\nu$. exact-$F$, exact-$F_p$, sf, Wald and $a\chi^2$ apply to the
coherence-type estimator \eqref{eq:est}, Haubrich being the classical
$\chi'^2$ limit of its pivot, $a\chi^2$ the law of
\citet{ElgarSebert1989}, and sf the scale-free interval of
Corollary~\ref{cor:nufree}; prod-$\chi'^2$ and the bootstrap use
\eqref{eq:haubrich}. The exact-$F$ and sf intervals stay within $0.005$
of nominal in every cell, and exact-$F$ is the narrower of the two;
their markers are dodged horizontally because their coverage values
coincide. (d) T8: the MSC interval \citep{WangTang2004} on bicoherence
data at $b^2=0.2,0.5,0.8$ (black) and on coherence data (grey), and the
conditional interval, plotted as exact-$F$ (blue). Numerical values:
Tables~S2-9, S2-11.}
\label{fig:coverage}
\end{figure*}

The exact-$F$ and sf intervals (Fig.~\ref{fig:coverage}(a), (b)) are
within $0.005$ of nominal in every cell, the second with no input scale
supplied. The coverage of exact-$F_p$ falls monotonically in $b^2$, to
$0.75$ at $b^2=0.8$ for every $N$. With $\nu$ estimated from $M=1$ bin
per factor, exact-$F$ covers $0.927$--$0.935$, $0.875$--$0.878$ and
$0.796$--$0.800$ at $b^2=0.2$, $0.5$ and $0.8$ over the three $N$; with
$M=10$ it covers $0.935$ at $b^2=0.8$, and with $M=100$
$0.948$--$0.951$ in every cell. Its mean widths are within $6\%$ of
those with the true $\nu$. The sf interval is $1.15$--$1.65$
times as wide as exact-$F$ in every cell (Fig.~\ref{fig:coverage}(c)),
the ratio largest at $b^2=0.8$ and rising with $b^2$ at $N=16$ and $32$.
At the untabulated $b^2=0$ both intervals are empty in $2.4$--$2.6\%$
of replicates.

The coverage of the Haubrich and $a\chi^2$ intervals does not improve
with $N$: Haubrich covers $0.88$--$0.89$, $0.74$--$0.75$ and
$0.48$--$0.49$ at $b^2=0.2$, $0.5$ and $0.8$, and $a\chi^2$ covers
$0.90$--$0.94$, $0.75$--$0.79$ and $0.50$, narrower than exact-$F$ in
every cell. The prod-$\chi'^2$ interval covers $0.93$--$0.94$ at
$b^2=0.2$ but $0.76$--$0.81$ at $0.8$, falling with $N$, and Wald covers
$0.73$--$0.88$. The bootstrap has the coverage closest to nominal among
the classical intervals except at $N=8$, $b^2=0.2$, where the
prod-$\chi'^2$ interval is closer; it remains below nominal, and at
$b^2=0.5$ and $0.8$ it is $1.4$--$3.8$ times wider than exact-$F$. In a
control at $N=32$ with input ordinates of constant modulus
(Section~S2.10), Haubrich and $a\chi^2$ cover $0.93$--$0.94$,
$0.88$--$0.90$ and $0.74$, Wald covers $0.92$, exact-$F$ stays nominal
and sf over-covers. Table~S2-9 gives coverage and mean width for every
cell, and Table~S2-10 the phase-randomization numbers.

\emph{T8.} The interval of \citet{WangTang2004} inverts \eqref{eq:wtmix}
in the true coherence, and by Section~\ref{sec:alt} that law is exact
only for a complex Gaussian regressor. T8 applies the interval
unchanged to the cross-bicoherence, with coherence data as a control,
using $K=10{,}000$ replicates per cell, $N\in\{16,32,64\}$ and
$b^2\in\{0.2,0.5,0.8\}$. Table~S2-11 tabulates the MSC
interval, the conditional interval \eqref{eq:ci}, and the plug-in
variant on the same windows. On coherence data the MSC interval
attains its nominal level, as does the conditional one; this checks the
implementation. On bicoherence data
the MSC interval is mis-calibrated, and the error does not decrease with
$N$ (Fig.~\ref{fig:coverage}(d)): at $b^2=0.8$ it covers less than the
conditional interval while the interval itself is $1.25$--$1.29$ times
wider. The conditional
interval is nominal in every cell, and the plug-in
variant degrades with $b^2$ as in T7.

\section{Discussion}\label{sec:discussion}

\subsection{Scope of the guarantee}\label{sec:scope}

The results are exact relative to a reference model that constrains the
response channel only; Section~\ref{sec:boundary} states the condition
and its sharpness, and Section~\ref{sec:setup} notes that the classical
$F$-test for coherence has the same status. Under the model, T1 and T2
agree with Theorems~\ref{thm:null} and~\ref{thm:alt}. In T1 the KS
tests of $p$ and $Q$ coincide, the two being monotone transforms, and
the agreement of the two regressor runs is the empirical content of
the ancillarity of $Q$. T2 checks the conditional Theorem~\ref{thm:alt}
row by row, and its fixed-regressor run confirms the factor two in
$\lambda(a)$. The plug-in law is narrower than \eqref{eq:wtmix} because
it fixes $\|a\|^2$ at $N\nu_a$ (Section~S2.1). Three departures from the model
change the conclusion: a non-Gaussian response at $f_3$, which is a
property of the law rather than of the sample size (Proposition~\ref{prop:sharp});
dependence between segments, where $50\%$ overlap gives an effective
sample size of about $0.80N$ and a test with rejection rate $0.092$ at
nominal $0.05$; and, for the scale-free interval alone, input ordinal energies
outside the hypothesis of Corollary~\ref{cor:nufree}, whose coverage
loss is measured in T6. T4 measures the first for a noise level that
varies across segments. The test stays within $0.009$ of its level, and
Theorem~\ref{thm:null} is exact for the spherical law. The interval is
not robust: the residual energy that normalizes the pivot has relative
variance $\varkappa_e/N$, so the large-$N$ variance of the pivot is
$r=(2(1-b^2)+\varkappa_eb^2)/(2-b^2)$ times nominal and the coverage
tends to $2\Phi(1.96/\sqrt r)-1$, with $\Phi$ the standard normal
distribution function (Section~S2.7). At $b^2=0.8$ this gives $0.905$
and $0.720$ for the two log-normal laws, close to the values at $N=512$,
and $0.694$ for the $t$ law with $5$ degrees of freedom, which the
coverage approaches slowly; with $3$ degrees of freedom the limit is
$0$. In T5 all three channels vary and the rates stay within about two
Monte Carlo standard errors of nominal, so
Corollary~\ref{cor:nullsharp} is not contradicted. The AR ordinates are
circular, complex Gaussian and independent across segments only up to
terms of order $1/L$
\citep{Brillinger2001}, and the Laplace
ordinates are within $O(L^{-1/2})$ of circular Gaussian by the
Berry--Esseen theorem \citep{Raic2019}; $K=20{,}000$ detects
neither departure. T5 thus measures the distance of these designs from
circular Gaussianity at $L=256$, not the law under a genuinely
non-Gaussian response, which T4 measures. T7 draws the
ordinates directly, so it does not distinguish the auto form
\eqref{eq:autocoh} from the cross form or capture taper leakage within
a segment.

\subsection{The input-side hypothesis}\label{sec:input}

The joint law of $(X,Y)$ does not enter the
conditional statements. Given $a$, the conditional law of $z$ depends on
the inputs only through $a$ itself, so the first two channels may be
colored, non-Gaussian, heavy-tailed, or non-stationary in window-wise
energy, and may be mutually dependent. If the two input ordinates are
dependent, the conditional laws are unchanged, but
$\tau\nu_a/(1+\tau\nu_a)$, the target of the $b^2$ intervals, equals
$b^2_{\mathrm H}$ \eqref{eq:b2pop} only if $\nu_a=S_X(f_1)S_Y(f_2)$. All that
Theorems~\ref{thm:null} and~\ref{thm:alt} require of $a$ is that it be a
function of the first two channels, so that conditioning on it is
legitimate. The one statement that carries an input-side hypothesis is
the scale-free interval of Corollary~\ref{cor:nufree}, which eliminates
$\nu$ by mixing over the law of $\xi$ and therefore has to assume that
law; the hypothesis is not needed by the null test, by the
interval for $\tau$, or by any statement in which $\nu$ is supplied.
What it assumes is an input energy law, not whiteness: normalized
squared moduli that are i.i.d.\ unit exponentials give
$\xi=(1/N)\sum_kU_kV_k$ free of the spectra, of their colouring and of
the input scale. The case of independent circular complex Gaussian
ordinates is the default because it is the one a stationary linear
process delivers
\citep{Brillinger2001}. A taper correlates the auto-form
ordinates at distinct bins at sidelobe order (Remark~\ref{rem:taper});
a non-Gaussian or non-stationary input leaves the conditional statement
of Theorem~\ref{thm:altweak} valid but in general makes \eqref{eq:cisf}
invalid.
In the auto form \eqref{eq:autocoh} the same hypothesis is exact at
$b^2=0$ and holds to $O(L^{-1/2})$ otherwise: a genuinely Gaussian
series has $c=0$, so a nonzero auto-bicoherence requires a
non-Gaussianity of that order.
In T6 the coverage of this interval, unlike the null rejection rate of
T5, depends on the input law: its error tracks the misspecified energy
variance $\Var(\xi)/(3/N)$ with the sign it predicts, while the
conditional interval with the true $\nu$, exact in every row, isolates
the input side. The correlated row differs from the baseline in nothing
but $\rho$, so what the corollary needs is the independence of the two
ordinates, not Gaussianity as such. For jointly stationary series this
correlation vanishes to leading order in $L$
\citep{Brillinger2001}; it requires a cyclostationary
dependence with cycle frequency $f_1-f_2$
\citep{GardnerNapolitanoPaura2006}. The failure is not graceful in
general, $33$ points in the compound-Gaussian row; there the conditional
interval for $\tau$, which needs no input model, is the appropriate
statement.

\subsection{Exactness for \texorpdfstring{$\tau$}{tau} and for
\texorpdfstring{$b^2$}{b2}}\label{sec:target}

Whiteness of $X$ and $Y$ appears only in Proposition~\ref{prop:pop}(iii)
and in the moment $\nu_a$ of Section~\ref{sec:inference}, neither of
which is a distributional statement. Since $\hat b^2$ and $Q$ involve
$\nu_a$ nowhere, what the conditioning buys is exactness for the
coupling ratio $\tau$; exactness for $b^2=\tau\nu_a/(1+\tau\nu_a)$
always costs either a supplied $\nu$ or an input energy law.
T7 measures this cost for the product regressor. The exact-$F$ and sf
intervals are nominal because the conditional pivot is exact row by
row; both are empty exactly when $Q$ is below the $\alpha/2$ quantile
of $F(2,2(N-1))$, hence equally often at $b^2=0$. The other two ways of avoiding a supplied
$\nu$ lose coverage (Remark~\ref{rem:citarget}). The plug-in energy of
exact-$F_p$ shifts the pivot at random, with standard deviation
$\sqrt3\,b/\sqrt{2-b^2}\approx1.41$ pivot standard deviations at
$b^2=0.8$, since $\Var(|a_k|^2)=3\nu_a^2$, against
$b/\sqrt{2-b^2}\approx0.82$ for the complex Gaussian regressor of T2. A
random shift of standard deviation $s$ reduces the coverage of a nominal
$95\%$ interval to about $2\Phi\bigl(1.96/\sqrt{1+s^2}\bigr)-1$, that
is $0.74$ and $0.87$, as observed in T7 and T2 (Table~S2-3); the loss is
a property of the regressor law rather than of the sample size. An
estimated $\nu$ moves the target instead: its shift of
$b\sqrt{2/M}/\sqrt{2-b^2}$ pivot standard deviations predicts, by the
same formula, coverage of $b^2$ of $0.92$, $0.87$ and $0.80$ at $b^2=0.2$, $0.5$ and $0.8$
for $M=1$, and $0.934$ at $b^2=0.8$ for $M=10$, as observed; the widths
being almost unchanged, the loss comes from the shifted target. The sf
interval keeps the coverage without $\nu$ at the cost of the width
required by an unknown input scale; the additional width comes from the
spread of $\xi$ (Remark~\ref{rem:nufree}). The test averages over the
realized energy, so in T3 its rejection rates follow \eqref{eq:powerxi}
rather than \eqref{eq:power}; likewise $h_\varkappa$ stabilizes only at
the $\varkappa$ of the regressor, with an error growing in $b^2$
(Section~S2.1), so $h_0$ and $h_1$ under-cover on the product regressor
and $h_3$ over-covers on the complex Gaussian one.

\subsection{Asymptotic calibrations and phase randomization}\label{sec:haubrich}

The product-of-spectra estimator \eqref{eq:haubrich} differs from the
coherence type only in the denominator and, under the hypotheses of
Proposition~\ref{prop:pop}, shares its population value. The exact laws of
Sections~\ref{sec:theory} and~\ref{sec:inference} are derived for the
denominator of \eqref{eq:est} and do not cover it, and
\citet{Haubrich1965} left its null density open. Its calibration
in the literature is asymptotic: with
$C_k=a_k\bar z_k/\sqrt{S_X(f_1)S_Y(f_2)S_Z(f_3)}$ and the
trispectrum contribution to $\Var(C_k)$ negligible (the classical weakly
nonlinear regime, which the test signal \eqref{eq:t6signal} of
Section~\ref{sec:sim} violates; there $\Var(C_k)=1+2b^2$), the central
limit theorem for averages \citep{Brillinger2001}, with the variance
$1-b^2$ of \citet[eq.~(28)]{KP1979}, gives
$\sqrt N(\bar C-b)\to\CN(0,1-b^2)$; \citet{Hinich1982} uses unit
variance instead. Hence
\begin{equation}\label{eq:nc2}
\frac{2N\hat b^2_{\mathrm H}}{1-b^2}\to\chi'^2(2,\lambda),
\qquad \lambda=\frac{2Nb^2}{1-b^2},
\end{equation}
whose noncentrality is the plug-in \eqref{eq:plugin} and whose null law is
the large-$N$ limit of the exact $F(2,2(N-1))$. The $a\chi^2$ approximation
of \citet{ElgarSebert1989} and the degrees-of-freedom rule of
\citet{ElgarGuza1988} are approximations in $N$, carried through to
tricoherence by \citet{ChandranElgarVanhoff1994}. In T7 the $\chi'^2$
limit, for the product form \eqref{eq:nc2} or for the coherence-type
pivot, the $a\chi^2$ interval and the Wald interval from \eqref{eq:var}
all fall below nominal, increasingly with $b^2$. For the coherence-type
pivot the limit discards the $\chi^2(2(N-1))$ residual-energy
denominator, and the mixing over $\|a\|^2$ widens the pivot
further \eqref{eq:varmix}; for the product form it fails at high $b^2$
because the test signal lies outside the weakly nonlinear regime it
assumes. The Wald interval uses the fixed-energy variance
\eqref{eq:var}, smaller than the mixed \eqref{eq:varmix}, and $\hat b^2$
is not normal in finite samples. The variance $2b^2(1-b^2)^3/N$ of the
$a\chi^2$ law \citep[eq.~(5)]{ElgarSebert1989}, which the limit for the
coherence-type pivot shares to first order, is $(1-b^2)/(1+b^2)$ times
\eqref{eq:varmix} with $\varkappa=3$, so a correctly centred interval
covers about $2\Phi\bigl(1.96\sqrt{(1-b^2)/(1+b^2)}\bigr)-1$, that is
$0.89$, $0.74$ and $0.49$ at $b^2=0.2$, $0.5$ and $0.8$, close to the
values at $N=32$. With input ordinates of constant modulus
($\varkappa=0$) the factor is $2(1-b^2)/(2-b^2)$, below $1$ at every
$b^2>0$, and predicts $0.94$, $0.89$ and $0.74$, as in the control of
T7. Percentile bootstrap intervals cannot contain $b^2=0$.

Phase randomization, the surrogate procedure of
\citet{SiuChon2009,Abe2024}, is exact at $b^2=0$ \citep{HemerikGoeman2018}: the
surrogates keep the moduli of the window triples and redraw their
arguments i.i.d.\ uniform, which under the null is their law given the
moduli, so the statistic and its surrogates are exchangeable. It cannot
be inverted: for
$b_0>0$ the noncentral $\chi^2$ law has spread $2\sqrt{1+\lambda}=O(\sqrt N)$,
against the fixed $\chi^2(2)$ shape of the $b^2=0$ surrogate, so a surrogate
reference distribution describes the statistic only at $b^2=0$; the
$p$-value does not depend on a hypothesized $b^2$, so there is no
interval to invert. Its exact use is
as a test of $b^2=0$. Where both tests apply it is the less powerful:
at $N=8$ and level $0.05$ it rejects in $0.24$, $0.65$ and $0.96$ of
the T7 replicates at $b^2=0.2$, $0.5$ and $0.8$, against $0.34$, $0.80$
and $0.99$ for $p=(1-\hat b^2)^{N-1}$ in T3 on the same signal model
(Tables~S2-10, S2-4). Its null asks less of the data: uniform arguments
given the moduli, against the Gaussian response of
Assumption~\ref{ass:null}.

\subsection{Relation to classical coherence}\label{sec:classical}

The exact null law is inherited rather than new: it is the law of the
classical coherence $F$-test,
$(N-1)|r|^2/(1-|r|^2)\sim F(2,2(N-1))$ under no coherence
\citep{AmosKoopmans1963,Carter1987}, and the cross-bicoherence keeps it
with the product $a_k=\tilde X_k(f_1)\tilde Y_k(f_2)$ in place of a
Gaussian ordinate. Under coupling the two problems differ through the
mixing over $\|a\|^2$. The interval of \citet{WangTang2004} inverts the
unconditional law \eqref{eq:wtmix}, which assumes
$\|a\|^2/\nu_a\sim\Gamma(N,1)$. For the product regressor $\varkappa=3$
instead of $1$ in \eqref{eq:varmix}, so $\|a\|^2/\nu_a$ is not gamma and
the negative-binomial form is unavailable; the MSC interval applied to
bicoherence data averages over the wrong law, an error that T8
shows does not decrease with $N$. What transfers is the conditional law
\eqref{eq:ncf}, which holds for a regressor of any law. The MSC interval
needs no spectral scale because $\Gamma(N,1)$ is free of $\nu_a$;
Corollary~\ref{cor:nufree} is its counterpart for the product regressor,
with $\Gamma(N,1)$ replaced by the law of $N\xi$, likewise free of
$\nu_a$ and of the spectra, at the cost of its input energy condition.

The correlation reading of \citet{HeForbes2022} is
a population statement. Its sample form is the regression \eqref{eq:reg}
under Assumption~\ref{ass:alt}: the parent-wave product is the regressor,
the sum-frequency amplitude the response, and the energy transfer the
coefficient $c$. The estimator then has the exact noncentral-$F$ law of
Section~\ref{sec:alt}. For such data, with averages over independent
segments, the results here give an exact $p$-value for the coupling and
an exact interval for $\tau$, that is, for the strength of the energy
transfer relative to the residual.

\subsection{Practical guidance}

We recommend the coherence-type estimator whenever a
finite-sample statement is wanted, in either its cross or its auto form;
the product form is preferable only for comparability with earlier
studies. We also recommend non-overlapping segments for the $F$-based
intervals, or the effective-$N$ factor $0.80$ under $50\%$ overlap
(T5). The intervals, unlike the test, also assume a noise level at
$f_3$ that is stable across segments (T4); where it varies, the factor
$r$ of Section~\ref{sec:scope}, with
$\varkappa_e$ estimated from the residual energies, indicates the
coverage to expect. The $a\chi^2$ interval of \citet{ElgarSebert1989} does not
replace the exact interval at moderate or strong coupling (T7). The classical bias and variance formulas for
the MSC \citep{Carter1987} assume a Gaussian
regressor ($\varkappa=1$); for the product regressor the leading-order
variance is \eqref{eq:varmix} with $\varkappa=3$.

The $p$-value $p=(1-\hat b^2)^{N-1}$ is pointwise, finite-sample and
parameter-free: a test of ``no third-order coupling at this bifrequency
pair, conditional on the two driving channels''. It is the
finite-sample form of the exponential null $N\hat b^2\sim\mathrm{Exp}(1)$
used by \texttt{rhosa} \citep{rhosa}, whose scale \citet{Abe2024} sets by
mode matching: $(1-\hat b^2)^{N-1}\approx e^{-(N-1)\hat b^2}$ for small
$\hat b^2$. Because these $p$-values are pointwise, a
false-discovery-rate procedure over many bifrequency pairs
(Benjamini--Hochberg, or the empirical null of
\citet{Schwartzman2008} used by \citet{Abe2024}) applies with a
correctly specified null; dependence between nearby pairs affects the
joint law, not the marginal calibration.

\section{Conclusion}\label{sec:conclusion}

The coherence-type cross-bicoherence is the coefficient of
determination of a one-predictor complex regression, and that identity
yields an exact finite-sample theory: a
$\mathrm{Beta}(1,N-1)$ null with $p$-value $(1-\hat b^2)^{N-1}$, a
conditional noncentral-$F$ law whose noncentrality is the realized
regressor energy, exact intervals for $\tau$ and for $b^2$ (with the
input scale supplied, or scale-free by
Corollary~\ref{cor:nufree}), and power and design formulas. The theory is exact
under the response-side conditions of Section~\ref{sec:boundary}. An
arbitrary input law, an unknown gain and any
residual direction leave the laws unchanged; within the spherical class
the condition on the response law is also necessary, and a response scale
that varies across the record removes the exactness.

Outside that boundary two conditions are needed: a common response
scale and, for statements about $b^2$, either a supplied input scale
$\nu$ or the input ordinal-energy law that makes the mixing law of the
energy scale-free. The corresponding procedure uses the coherence-type
estimator, conditions on the realized energy rather than substitutes
$N\nu_a$, takes $\nu$ from marginal spectra pooled over many bins, and mixes over the
exact law of the realized energy when the input ordinal energies obey
that law.

\section*{Acknowledgment}

This work was supported by JSPS KAKENHI under Grant JP24K15700.

The author used generative artificial intelligence tools, DeepSeek~V4.1~Flash
and Claude~Opus~5.5, in preparing this article.
DeepSeek~V4.1~Flash was used to write the R code that implements the simulations
of Section~\ref{sec:sim} and Section S2.
Claude~Opus~5.5 was used to write the R code that produces figures and tables,
to format the references, and to edit the English of the manuscript.
The author verified all AI-assisted material for accuracy and takes full
responsibility for the content of this article.

\bibliographystyle{IEEEtranN}
\bibliography{xbc}

\clearpage

\makeatletter
\setlength{\@fptop}{0pt}
\setlength{\@fpsep}{8pt plus 2pt}
\setlength{\@fpbot}{0pt plus 1fil}
\setlength{\@dblfptop}{0pt}
\setlength{\@dblfpsep}{4pt plus 2pt}
\setlength{\@dblfpbot}{0pt plus 1fil}
\makeatother

\twocolumn[{%
\begin{center}
{\Large\bfseries Supplemental Material}
\end{center}
\vspace{0.5em}}]

\setcounter{section}{0}
\renewcommand{\thesection}{S\arabic{section}}
\renewcommand{\theHsection}{S\arabic{section}}
\section{Proofs of the distributional lemmas}\label{app:proofs}

This supplement supplies the algebra behind the statements in the main
text. Sections~S1.1 and~S1.2 support Theorems~\ref{thm:null}
and~\ref{thm:alt}; S1.3 supplies the fixed-energy variance quoted in
Section~\ref{sec:inference}; S1.4 and S1.6 prove the two sharpness
results; and S1.5 treats the law of the energy ratio. Every result below
is stated in the main text before it is used, and citations refer to its
reference list.

\subsection*{S1.1\hspace{1em}Orthogonal projections of a circular complex Gaussian}

Let $e\sim\CN(0,\sigma^2I_N)$ and let $P$ be an orthogonal projection
of complex rank $r$, with $Q=I-P$ of complex rank $N-r$. Then $Pe$
and $Qe$ are independent circular complex Gaussians with covariances
$\sigma^2P$ and $\sigma^2Q$.

\emph{Proof.} Write $e=x+iy$ with $x,y$ independent $N(0,\frac{\sigma^2}{2}I_N)$.
The real and imaginary parts of $Pe$ and $Qe$ are jointly normal, and
the cross-covariances between the parts of $Pe$ and those of $Qe$ are
linear combinations of the entries of $\E[(Pe)(Qe)^{*}]$ and
$\E[(Pe)(Qe)^{\mathsf T}]$. Both vanish:
\[
\E\bigl[(Pe)(Qe)^{*}\bigr]=P\,\E[ee^{*}]\,Q^{*}
=\sigma^2P Q=\sigma^2P(I-P)=0,
\]
using $Q^{*}=Q=I-P$ and $PQ=P-P^2=0$, and
$\E[(Pe)(Qe)^{\mathsf T}]=P\,\E[ee^{\mathsf T}]\,Q^{\mathsf T}=0$ because
$e$ is circular, $\E[ee^{\mathsf T}]=0$. Hence $Pe$ and $Qe$ are
independent. The real blocks themselves need not be: for instance
$\E[(Px)(Qx)^{\mathsf T}]=\frac{\sigma^2}{2}PQ^{\mathsf T}$ is nonzero in
general, and it is the circularity of $e$ that cancels it. Circularity of
$Pe$ and $Qe$ follows in the same way from $\E[ee^{\mathsf T}]=0$. \qed

Applied with $P=P_a=aa^{*}/\|a\|^2$ (complex rank one) and
$Q=I-P_a$ (complex rank $N-1$), this gives the independence of
$\langle a,e\rangle$ and $e_\perp$ used in the proofs of
Theorems~\ref{thm:null} and~\ref{thm:alt}. The same argument shows that
$2|\langle a,e\rangle|^2/(\sigma^2\|a\|^2)\sim\chi^2(2)$ and
$2\|e_\perp\|^2/\sigma^2\sim\chi^2(2(N-1))$: a circular complex
Gaussian of complex dimension $d$ has $2d$ real coordinates, each
$N(0,\sigma^2/2)$, so twice its squared norm is $\chi^2(2d)$.

\subsection*{S1.2\hspace{1em}The beta--gamma identity}

If $U\sim\chi^2(2j)$ and $V\sim\chi^2(2k)$ are independent, then
$U/(U+V)\sim\mathrm{Beta}(j,k)$. \emph{Proof.} $U/2\sim\Gamma(j,1)$,
$V/2\sim\Gamma(k,1)$, and if $G_1\sim\Gamma(j,1)$,
$G_2\sim\Gamma(k,1)$ are independent then
$G_1/(G_1+G_2)\sim\mathrm{Beta}(j,k)$ and $G_1+G_2$ is independent of
the ratio. \qed

In the proof of Theorem~\ref{thm:null} this is applied with $j=1$ and
$k=N-1$, so that $\hat b^2\sim\mathrm{Beta}(1,N-1)$; the density
$(N-1)(1-w)^{N-2}$ then gives the survival function $(1-w)^{N-1}$.
Writing $Q=(N-1)U/V$ and dividing numerator and denominator by their
degrees of freedom produces the $F(2,2(N-1))$ form.

\subsection*{S1.3\hspace{1em}The delta-method variance}

Throughout, $\lambda=2Nb^2/(1-b^2)\to\infty$ and
$r=2m/\lambda\to(1-b^2)/b^2$: this is the expansion at
the plug-in energy $\|a\|^2=N\nu_a$, and it is the leading term of the
\emph{conditional} variance of $\hat b^2$ given $a$. The average over the
realized energy is a separate calculation, recorded in Section~S2.1.
With $W=A/\lambda$, $V=U_2/(2m)$ independent,
$\E W=1+2/\lambda$, $\Var W=4(1+\lambda)/\lambda^2$,
$\E V=1$, $\Var V=1/m$, and $\hat b^2=W/(W+rV)$ where
$r=2m/\lambda$, the delta method at $(1,1)$ gives
\[
\Var(\hat b^2)
=\Bigl(\frac{rb^4}{1}\Bigr)^2\frac{4(1+\lambda)}{\lambda^2}
+\Bigl(\frac{rb^4}{1}\Bigr)^2\frac{1}{m}+o(N^{-1}),
\]
where $b^2=1/(1+r)$. Using $r\to(1-b^2)/b^2$,
$1+\lambda\sim\lambda=2m/r$ and $m\sim N$,
\[
\begin{split}
\Var(\hat b^2)&=r^2b^8\Bigl(\frac{2r}{N}+\frac1N\Bigr)+o(N^{-1})\\
&=\frac{b^2(1-b^2)^2(2-b^2)}{N}+o(N^{-1}),
\end{split}
\]
which is \eqref{eq:var}.

\subsection*{S1.4\hspace{1em}Proof of the sharpness proposition}

Let $z=ca+e$ with $e=RU$, $U$ uniform on the complex unit sphere of
$\C^N$ and $U\indep R$. Write $\check a=a/\|a\|$,
$u=\langle\check a,z\rangle$, $V=|\langle\check a,U\rangle|^2$ and
$m=N-1$. Since $ca$ lies entirely along $\check a$,
\[
u=c\|a\|+R\langle\check a,U\rangle,
\qquad
W=\|e\|^2\bigl(1-V\bigr),
\]
because the component of $e$ orthogonal to $\check a$ has squared norm
$\|e\|^2(1-V)$. As $Q$ follows an $F$ law, $W>0$ a.s., so
$\|e\|^2=R^2>0$ and $V<1$ a.s. Hence
\[
\frac{Q}{|c|^2}
=(N-1)\frac{\bigl|\|a\|+R\langle\check a,U\rangle/c\bigr|^2}{W}
\;\longrightarrow\;
\frac{m\|a\|^2}{W}
\qquad\text{a.s.}
\]
as $|c|\to\infty$.

On the other side, $Q\sim F(2,2m,\lambda)$ with
$\lambda=2|c|^2\|a\|^2/\sigma^2$ can be written
\[
Q=\frac{A/2}{2G/(2m)}=\frac{mA}{2G},
\]
with $A\sim\chi'^2(2,\lambda)$ and $G\sim\Gamma(m,1)$ independent, since
$2G\sim\chi^2(2m)$. A
noncentral $\chi^2$ with two degrees of freedom is
$(\sqrt\lambda+Z_1)^2+Z_2^2$ with $Z_1,Z_2$ i.i.d.\ standard normal, so
$A/|c|^2\to\lambda/|c|^2=2\|a\|^2/\sigma^2$ in probability. Hence
\[
\frac{Q}{|c|^2}=\frac{m\,(A/|c|^2)}{2G}
\;\longrightarrow\;
\frac{m\|a\|^2}{\sigma^2G}
\qquad\text{in distribution.}
\]
Equating the two limits and cancelling $m\|a\|^2$ gives
\begin{equation}\label{eq:sharp-key}
\|e\|^2(1-V)\;\overset{d}{=}\;\sigma^2G,
\qquad G\sim\Gamma(m,1),
\end{equation}
with $V\indep R$.

For $X>0$ let $M_X(s)=\E[X^{s-1}]$ denote the Mellin transform on the
line $s=1+it$, $t\in\R$, where it is finite: $M_X(1+it)=\E[e^{it\log X}]$
is the characteristic function of $\log X$, which determines the law of
$X$. For $1-V\sim\mathrm{Beta}(m,1)$,
\[
M_{1-V}(s)=\int_0^1m\,x^{m+s-2}dx=\frac{m}{m+s-1}\neq0,
\]
and for $\sigma^2G$ with $G\sim\Gamma(m,1)$,
$M_{\sigma^2G}(s)=\sigma^{2(s-1)}\Gamma(m+s-1)/\Gamma(m)$. Independence
of $R$ and $V$ factors the transform in \eqref{eq:sharp-key}, so
\[
M_{\|e\|^2}(s)=\frac{M_{\sigma^2G}(s)}{M_{1-V}(s)}
=\sigma^{2(s-1)}\frac{\Gamma(m+s)}{\Gamma(m+1)},
\]
using $\Gamma(m+s)=(m+s-1)\Gamma(m+s-1)$ and $\Gamma(m+1)=m\Gamma(m)$.
The last expression is the Mellin transform of
$\sigma^2\Gamma(N,1)$ with $N=m+1$, so
$\|e\|^2\sim\sigma^2\Gamma(N,1)$ and $e=RU$ is circular complex Gaussian.
\qed

\subsection*{S1.5\hspace{1em}The law of the energy ratio}

For the product regressor the two ordinates are independent circular
complex Gaussians, so after normalisation $|X_k(f_1)|^2$ and
$|Y_k(f_2)|^2$ are independent $\mathrm{Exp}(1)$ and
\[
\xi=\frac{1}{N}\sum_{k=1}^NU_kV_k,
\qquad U_k,V_k\stackrel{\text{iid}}{\sim}\mathrm{Exp}(1).
\]
One product has a closed form. With $K_\nu$ the modified Bessel function
of the second kind and $E_1$ the exponential integral, the integral
representation of $K_\nu$ \citep[(10.32.10)]{DLMF} gives $UV$ the density
$\int_0^\infty e^{-u-t/u}u^{-1}du=2K_0(2\sqrt t)$ and the distribution
function $1-\int_0^\infty e^{-u-t/u}du=1-2\sqrt t\,K_1(2\sqrt t)$; its
Laplace transform is
$\E e^{-sUV}=\E(1+sU)^{-1}=e^{1/s}E_1(1/s)/s$ \citep[(6.7.1)]{DLMF}. Since $\E UV=1$ and
$\E(UV)^2=(\E U^2)^2=4$, $\Var(UV)=3$, so $\E\xi=1$ and $\Var\xi=3/N$ for every $N$: no
parameter of the input enters the law of $\xi$, and the value $3$ is the
$\varkappa=3$ of Section~\ref{sec:inference}. The law of $\xi$ is the $N$-fold convolution
of $2K_0(2\sqrt t)$, which has no elementary closed form, so
\eqref{eq:cisf} is evaluated by tabulating that convolution once per $N$
and averaging the noncentral-$F$ distribution function over it.

\subsection*{S1.6\hspace{1em}Proof of the sharpness corollary}

If $f$ is $\CN(0,\sigma^2)$ the hypothesis of
Corollary~\ref{cor:nullsharp} holds by Assumption~\ref{ass:null}.
Conversely, a uniform direction independent of the radius makes the law
of $z$, and with $f$ continuous its product density, invariant under
every unitary map \citep{Delmas2025}. The argument below
needs $\log f$, so first note that $f$ cannot vanish. Invariance under
the unitary rotation of a single coordinate makes $f$ radial,
$f=\varphi(|\cdot|)$: fix the other coordinates at a point $w_0$ with
$f(w_0)\neq0$, which exists because $\int f=1$. Invariance under the
$45^\circ$ rotation of two coordinates gives, after cancelling the
common remaining factors, for $A,B\ge0$,
\[
\varphi(\sqrt{A})\varphi(\sqrt{B})=\varphi(\sqrt{(A+B)/2})^2 .
\]
A zero $\varphi(r_0)=0$ with $r_0>0$ therefore propagates to
$\varphi(r_0/2^{n/2})=0$, hence to $\varphi(0)=0$ by continuity, and
then $A=0$ gives $\varphi\equiv0$, contradicting $\int f=1$. So $f>0$,
and $g(r):=\log\varphi(\sqrt r)$ is a continuous real function on
$[0,\infty)$ satisfying $2g((A+B)/2)=g(A)+g(B)$ for all $A,B\ge0$ by
the identity above. The continuous solutions of this midpoint identity
on a half-line are affine, so $g(r)=g(0)+r\,(g(1)-g(0))$; equivalently
$\log f(z)=g(0)+\beta|z|^2$, and integrability forces $\beta<0$.

\section{Additional simulation detail}\label{app:simdetail}

This supplement records the methods behind Section~\ref{sec:sim} in
detail (the variance asymptotics of the exact mixture, the overlap
calculation, the design of the experiments and the definitions of the
intervals) and the numerical results of T1--T8 in tables. The results
are described in Section~\ref{sec:sim}.

\setcounter{table}{0}
\renewcommand{\thetable}{S2-\arabic{table}}
\renewcommand{\theHtable}{S2-\arabic{table}}
\setcounter{figure}{0}
\renewcommand{\thefigure}{S2-\arabic{figure}}
\renewcommand{\theHfigure}{S2-\arabic{figure}}

\begin{table*}[t]
\centering
\caption{Design of the experiments; $K$ is the number of replicates per
cell (per $N$ in T1).}
\label{tab:design-sim}
\scriptsize
\setlength{\tabcolsep}{3pt}
\begin{tabularx}{\textwidth}{@{}l >{\raggedright\arraybackslash\hsize=1.05\hsize}X >{\raggedright\arraybackslash\hsize=0.95\hsize}X l r r@{}}
\toprule
 & model & purpose & $N$ & $K$ & seed\\
\midrule
T1 & $a_k,z_k$ i.i.d.\ $\CN(0,1)$; also fixed $a$ & exact null & $4,8,16,32,64$ & $200{,}000$ & 20261106\\
T2 & $z_k=ca_k+e_k$, complex Gaussian $a$ & conditional alternative & $8,16,32$ & $30{,}000$ & 20261107\\
T3 & product regressor \eqref{eq:t6signal} & power and stabilizers & $8,16,32$ & $30{,}000$ & 20261107\\
T4 & product regressor, response noise law varied & response misspecification & $8$--$512$ & $20{,}000$ & 20261108\\
T5 & three series in segments of $L=256$ points & robustness & $128$ ($255$ overlap) & $20{,}000$ & 20261108\\
T6 & product regressor, input law varied & input misspecification & $8,16,32$ & $10{,}000$ & 20261124\\
T7 & product regressor; eight intervals, exact-$F$ also with $\hat\nu$ & interval comparison ($B=1000$) & $8,16,32$ & $10{,}000$ & 20261109\\
T8 & product vs Gaussian regressor & transfer of MSC interval & $16,32,64$ & $10{,}000$ & 20261112\\
\bottomrule
\end{tabularx}
\end{table*}

\begin{table*}[!t]
\centering
\caption{T1 exact null ($K=200{,}000$ replicates per $N$). The KS test
of $p=(1-\hat b^2)^{N-1}$ and of $Q$ gives identical $p$-values; CvM is the statistic $W^2$ for
$\mathrm{Beta}(1,N-1)$, whose asymptotic $5\%$ critical value is $0.461$. Deviations
are relative to $1/N$ and to $(N-1)/(N^2(N+1))$; the fixed-regressor run
has $\|a\|^2=1$ (deviations at most $0.24\%$ and $0.87\%$, not shown).}
\label{tab:t1}
\small
\setlength{\tabcolsep}{6pt}
\begin{tabular}{@{}lrrrr@{}}
\toprule
$N$ & KS $p$ (ran.) & KS $p$ (fix.) & CvM $W^2$ (ran.) & CvM $W^2$ (fix.)\\
\midrule
4  & 0.5057 & 0.5337 & 0.168 & 0.087\\
8  & 0.6349 & 0.9070 & 0.090 & 0.089\\
16 & 0.5487 & 0.0318 & 0.176 & 0.331\\
32 & 0.0316 & 0.5208 & 0.449 & 0.108\\
64 & 0.4415 & 0.4529 & 0.162 & 0.088\\
\bottomrule
\end{tabular}

\smallskip
\begin{tabular}{@{}lrrrr@{}}
\toprule
$N$ & $\E[\hat b^2]$ & dev (ran.) & $\Var(\hat b^2)$ & dev (ran.)\\
\midrule
4  & 0.25031 & $+0.12\%$ & 0.03764 & $+0.4\%$\\
8  & 0.12501 & $+0.01\%$ & 0.01216 & $+0.1\%$\\
16 & 0.06240 & $-0.16\%$ & 0.00346 & $+0.3\%$\\
32 & 0.03111 & $-0.45\%$ & 0.00091 & $-1.1\%$\\
64 & 0.01565 & $+0.16\%$ & 0.00024 & $0.0\%$\\
\bottomrule
\end{tabular}
\end{table*}

\subsection*{S2.1\hspace{1em}The mixing gap in the variance}

The averaged variance is governed by the shape of the mixing law
through one scale-free number, $\varkappa=\Var(|a_k|^2)/\nu_a^2$: to
leading order in $N^{-1}$ nothing else enters, because the averaged
variance is a second-order Taylor expansion of the row-exact variance
in the energy fluctuation. The $\varkappa=1$ case (a complex Gaussian
regressor, the design of T2) is closed form and checks the quadrature;
the $\varkappa=3$ case (the product regressor) is the design of T3 and
of the estimator of Section~\ref{sec:inference}, so T3 and T6--T8
evaluate it.

\emph{$\varkappa=1$.} The exact unconditional variance is obtained by
quadrature over $\|a\|^2\sim\Gamma(N,\nu_a)$ of the row-exact mixture.
Unlike the fixed-energy expansion of Section~S1.3, the exact
unconditional limit is simple and different:
$\Var_{\mathrm{mix}}\cdot N\to2b^2(1-b^2)^2$, approached monotonically
at $N\in\{128,256,512\}$ (at $b^2=0.5$,
$\Var_{\mathrm{mix}}\cdot N$ is $0.2485$, $0.2493$, $0.2496$ against the
limit $0.2500$) and confirmed to four digits by exact summation at $N=8192$,
using the negative-binomial marginal of $M$ after integrating out
$\|a\|^2$. The fixed-energy coefficient
$b^2(1-b^2)^2(2-b^2)$ becomes $2b^2(1-b^2)^2$ ($0.1875$
against $0.250$ at $b^2=0.5$). The same mixing enters any transform of $\hat b^2$: at
the plug-in energy the fixed-energy stabilizer $h_0$ of \eqref{eq:hk} has
$\Var(h_0(\hat b^2))\sim1/N$, whereas averaged over $\Gamma(N,1)$ the limit
is $2/\bigl((2-b^2)N\bigr)$, i.e.\ $1.11$, $1.33$, $1.67$ times $1/N$ at
$b^2=0.2,0.5,0.8$; the matched $h_1$ keeps the limit $1/N$ (the
$\varkappa=1$ control in Table~\ref{tab:t3}).

\emph{$\varkappa=3$.} For the product regressor the energy is not gamma:
$\|a\|^2/\nu_a=N\xi$ with $\xi$ the ratio of Section~S1.5, and the mixture is
over the tabulated law of $\xi$. The same expansion then gives the
variance coefficient $b^2(1-b^2)^2(2+2b^2)$. At $b^2=0.5$ this is
$0.375$ against the fixed-energy $0.1875$. The limit for $h_0$
becomes $2(1+b^2)/\bigl((2-b^2)N\bigr)$, i.e.\ $1.33$, $2.00$, $3.00$ times
$1/N$ at $b^2=0.2,0.5,0.8$, while the matched $h_3$ of \eqref{eq:hk}
keeps $1/N$; Table~\ref{tab:t3} gives the values measured in T3. At $N=256$ the exact mixture gives
$\Var\cdot N=0.304$, $0.372$, $0.116$ and a simulation of the estimator
($200{,}000$ replicates) $0.303$, $0.374$, $0.116$, against the limits
$0.307$, $0.375$, $0.115$, and against $0.256$, $0.250$,
$0.064$ for $\varkappa=1$.

\subsection*{S2.2\hspace{1em}Overlap and the effective sample size}

In the $50\%$ overlap design of T5 (255 windows, step $128$)
consecutive windows share $L/2$ samples,
so the window DFTs are MA(1) processes,
$\tilde X_w(f)=D_w(f)+(-1)^fD_{w+1}(f)$ with $D_w$ the DFT of the $w$-th
half-block zero-padded to $L$ points. Hence $z_w=D_w-D_{w+1}$ has lag-one correlation $-1/2$ and,
at the bins $f_1=26$ (even) and $f_2=51$ (odd),
$a_w=(D^x_w+D^x_{w+1})(D^y_w-D^y_{w+1})$ has lag-one correlation
$-1/4$, while $a$ and $z$ remain independent, so that to first order
$\E[\hat b^2]\approx(1+2\cdot\frac12\cdot\frac14)/N=1.25/N$, that is,
$N_{\mathrm{eff}}\approx0.80N$. This structure was verified numerically
to $2\times10^{-14}$; the MA(1) row of Table~\ref{tab:t4} reconstructs
it with i.i.d.\ complex Gaussians.

\subsection*{S2.3\hspace{1em}Design of the experiments}

Table~\ref{tab:design-sim} lists the model, grid, replicate count and
seed of each experiment; the models themselves are described in
Section~\ref{sec:sim}.

\subsection*{S2.4\hspace{1em}T1: the exact null}

Table~\ref{tab:t1} gives the KS and Cram\'er--von Mises (CvM)
statistics and the moments at the five sample sizes.

\subsection*{S2.5\hspace{1em}T2: the conditional alternative}

The check is per row: for each replicate $i$,
$U_i=F_Q(Q_i;2,2(N-1),2|c|^2\|a_i\|^2/\sigma^2)$ with the row-exact
noncentrality. Table~\ref{tab:t2} gives the KS $p$-values of the nine
cells, the simulated and exact unconditional moments and the coverage
of the plug-in interval; its caption gives the fixed-regressor run.

\begin{table*}[!t]
\centering
\caption{T2 conditional alternative ($K=30{,}000$ per cell). KS $p$:
per-row PIT with the row-exact noncentrality; exact moments:
unconditional, by quadrature; last column: coverage of the equal-tailed
plug-in interval. A fixed regressor with $\|a\|^2=17.8532$ and
$200{,}000$ draws gives KS $p=0.210$ against
$F(2,30,35.706)$, $\E[\hat b^2]=0.54964$ against $0.54989$ and
$\Var(\hat b^2)=0.01042$ against $0.01039$.}
\label{tab:t2}
\footnotesize
\setlength{\tabcolsep}{3pt}
\begin{tabular}{@{}llrrrrrr@{}}
\toprule
$N$ & $b^2$ & KS $p$ & $\E$ sim & $\E$ ex. & $\Var$ sim & $\Var$ ex. & $95\%$ cov\\
\midrule
8  & 0.2 & 0.5700 & 0.28440 & 0.28379 & 0.028463 & 0.028216 & 0.9424\\
8  & 0.5 & 0.5729 & 0.53512 & 0.53536 & 0.027698 & 0.027745 & 0.9143\\
8  & 0.8 & 0.3750 & 0.80602 & 0.80620 & 0.008709 & 0.008705 & 0.8743\\
16 & 0.2 & 0.2157 & 0.24036 & 0.24097 & 0.015038 & 0.014940 & 0.9389\\
16 & 0.5 & 0.1622 & 0.51707 & 0.51663 & 0.014782 & 0.014810 & 0.9117\\
16 & 0.8 & 0.2583 & 0.80269 & 0.80277 & 0.004232 & 0.004196 & 0.8689\\
32 & 0.2 & 0.3330 & 0.21952 & 0.22025 & 0.007648 & 0.007718 & 0.9386\\
32 & 0.5 & 0.4826 & 0.50823 & 0.50806 & 0.007704 & 0.007618 & 0.9116\\
32 & 0.8 & 0.4599 & 0.80153 & 0.80132 & 0.002039 & 0.002050 & 0.8713\\
\bottomrule
\end{tabular}
\end{table*}

\subsection*{S2.6\hspace{1em}T3: power and the stabilizers}

Table~\ref{tab:t3} gives the power and the stabilizer intervals in all
nine cells, and Table~\ref{tab:design} the least $N$ for a given power;
Fig.~\ref{fig:design} of the main text shows the power in (a), the least
$N$ in (b) and the coverage in (c) and (d). The stabilizer intervals of
\eqref{eq:hk} and the scale-free interval \eqref{eq:cisf} are computed on
the same draws. A control repeats the stabilizer intervals on the
complex Gaussian regressor of T2 ($\varkappa=1$; same grid and $K$, seed
20261206).

\begin{table*}[!t]
\centering
\caption{T3 power and stabilizers ($K=30{,}000$ per cell). Upper panel,
product regressor ($\varkappa=3$): power emp is the empirical rejection
rate of $p<0.05$; power mix is \eqref{eq:powerxi}, averaged over the
tabulated law of $\xi$; power plug-in is \eqref{eq:power} at
$\|a\|^2=N$; cov.\ is the coverage of the nominal $95\%$ interval from
$h_0$, $h_1$, $h_3$ \eqref{eq:hk} or the scale-free \eqref{eq:cisf} (sf)
on the same draws. Lower panel: for the product regressor, the mean
width of the $h_1$ interval relative to that of $h_3$ and
$N\Var(h_\varkappa(\hat b^2))$; for the complex Gaussian regressor of T2
($\varkappa=1$, seed 20261206), the coverage and
$N\Var(h_\varkappa(\hat b^2))$. Rows $N=\infty$: the limits $v=(2+(\varkappa'-1)b^2)/(2+(\varkappa-1)b^2)$
of $N\Var(h_\varkappa(\hat b^2))$ under the true $\varkappa'$ and the
coverage limits $2\Phi(1.96/\sqrt v)-1$.}
\label{tab:t3}
\scriptsize
\setlength{\tabcolsep}{5pt}
\begin{tabular}{@{}llrrrrrrrr@{}}
\toprule
$N$ & $b_0^2$ & power emp & power mix & power plug-in & $h_0$ cov. &
$h_1$ cov. & $h_3$ cov. & sf cov. & $h_3$/sf width\\
\midrule
8  & 0.2 & 0.3362 & 0.3340 & 0.3434 & 0.9034 & 0.9291 & 0.9618 & 0.9488 & 1.000\\
8  & 0.5 & 0.7963 & 0.7968 & 0.9029 & 0.8269 & 0.8863 & 0.9505 & 0.9511 & 0.959\\
8  & 0.8 & 0.9900 & 0.9909 & 1.0000 & 0.7395 & 0.8503 & 0.9473 & 0.9512 & 0.956\\
16 & 0.2 & 0.6291 & 0.6307 & 0.6706 & 0.9083 & 0.9295 & 0.9586 & 0.9516 & 0.990\\
16 & 0.5 & 0.9827 & 0.9820 & 0.9989 & 0.8311 & 0.8887 & 0.9500 & 0.9505 & 0.978\\
16 & 0.8 & 1.0000 & 1.0000 & 1.0000 & 0.7474 & 0.8577 & 0.9492 & 0.9499 & 0.991\\
32 & 0.2 & 0.9154 & 0.9159 & 0.9473 & 0.9092 & 0.9273 & 0.9522 & 0.9503 & 0.987\\
32 & 0.5 & 0.9999 & 0.9999 & 1.0000 & 0.8341 & 0.8907 & 0.9495 & 0.9499 & 0.991\\
32 & 0.8 & 1.0000 & 1.0000 & 1.0000 & 0.7442 & 0.8552 & 0.9492 & 0.9489 & 1.000\\
\midrule
$\infty$ & 0.2 & -- & -- & -- & 0.9104 & 0.9264 & 0.9500 & -- & --\\
$\infty$ & 0.5 & -- & -- & -- & 0.8342 & 0.8905 & 0.9500 & -- & --\\
$\infty$ & 0.8 & -- & -- & -- & 0.7422 & 0.8560 & 0.9500 & -- & --\\
\bottomrule
\end{tabular}

\smallskip
\begin{tabular}{@{}llrrrrrrrrrr@{}}
\toprule
& & \multicolumn{4}{c}{product regressor, $\varkappa=3$} &
\multicolumn{6}{c}{complex Gaussian regressor, $\varkappa=1$}\\
\cmidrule(lr){3-6}\cmidrule(lr){7-12}
& & $h_1$/$h_3$ & \multicolumn{3}{c}{$N\Var(h_\varkappa(\hat b^2))$} &
\multicolumn{3}{c}{cov.} & \multicolumn{3}{c}{$N\Var(h_\varkappa(\hat b^2))$}\\
\cmidrule(lr){4-6}\cmidrule(lr){7-9}\cmidrule(lr){10-12}
$N$ & $b^2$ & width & $h_0$ & $h_1$ & $h_3$ & $h_0$ & $h_1$ & $h_3$ & $h_0$ & $h_1$ & $h_3$\\
\midrule
8  & 0.2 & 0.894 & 1.26 & 1.05 & 0.82 & 0.9074 & 0.9343 & 0.9679 & 1.16 & 0.97 & 0.75\\
8  & 0.5 & 0.857 & 2.03 & 1.48 & 0.98 & 0.8743 & 0.9261 & 0.9741 & 1.54 & 1.11 & 0.73\\
8  & 0.8 & 0.774 & 3.00 & 1.82 & 1.03 & 0.8290 & 0.9226 & 0.9811 & 1.95 & 1.16 & 0.64\\
16 & 0.2 & 0.898 & 1.29 & 1.12 & 0.91 & 0.9237 & 0.9448 & 0.9693 & 1.13 & 0.99 & 0.80\\
16 & 0.5 & 0.844 & 2.02 & 1.50 & 1.00 & 0.8881 & 0.9359 & 0.9771 & 1.45 & 1.07 & 0.71\\
16 & 0.8 & 0.759 & 2.97 & 1.79 & 1.01 & 0.8502 & 0.9365 & 0.9863 & 1.80 & 1.08 & 0.60\\
32 & 0.2 & 0.903 & 1.33 & 1.18 & 0.97 & 0.9273 & 0.9428 & 0.9659 & 1.15 & 1.02 & 0.84\\
32 & 0.5 & 0.833 & 1.99 & 1.48 & 0.99 & 0.9001 & 0.9438 & 0.9804 & 1.39 & 1.03 & 0.68\\
32 & 0.8 & 0.751 & 3.00 & 1.81 & 1.01 & 0.8605 & 0.9444 & 0.9886 & 1.74 & 1.04 & 0.58\\
\midrule
$\infty$ & 0.2 & -- & 1.33 & 1.20 & 1.00 & 0.9370 & 0.9500 & 0.9682 & 1.11 & 1.00 & 0.83\\
$\infty$ & 0.5 & -- & 2.00 & 1.50 & 1.00 & 0.9104 & 0.9500 & 0.9836 & 1.33 & 1.00 & 0.67\\
$\infty$ & 0.8 & -- & 3.00 & 1.80 & 1.00 & 0.8710 & 0.9500 & 0.9915 & 1.67 & 1.00 & 0.56\\
\bottomrule
\end{tabular}
\end{table*}

\begin{table*}[!t]
\centering
\caption{Minimum number of independent segments $N$ for power $0.8$
and $0.9$ at level $\alpha=0.05$, from the plug-in power
\eqref{eq:power} and from the energy-averaged power \eqref{eq:powerxi}
under the input energy law of Corollary~\ref{cor:nufree}. In
parentheses: the power \eqref{eq:powerxi} at the $N$ given by
\eqref{eq:power}.}
\label{tab:design}
\small
\begin{tabular}{ccccc}
\toprule
 & \multicolumn{2}{c}{$80\%$ power} & \multicolumn{2}{c}{$90\%$ power}\\
\cmidrule(lr){2-3}\cmidrule(lr){4-5}
$b_0^2$ & \eqref{eq:power} & \eqref{eq:powerxi}
 & \eqref{eq:power} & \eqref{eq:powerxi}\\
\midrule
0.05 & 94 (0.793) & 96 & 122 (0.891) & 126\\
0.10 & 45 (0.779) & 48 & 59 (0.884)  & 63\\
0.20 & 21 (0.760) & 24 & 27 (0.862)  & 31\\
0.50 & 7 (0.733)  & 9  & 8 (0.797)   & 11\\
\bottomrule
\end{tabular}
\end{table*}

\subsection*{S2.7\hspace{1em}T4: misspecified response}

In Table~\ref{tab:t4resp} $w_k$ in \eqref{eq:t6signal} is replaced by
$e_k=s_kg_k$, with $g_k$ i.i.d.\ $\CN(0,1)$, $s_k$, $g_k$ and $a$
independent, $\E s_k^2=1$, and $\log s_k^2\sim\mathcal
N(-\varsigma^2/2,\varsigma^2)$ or $s_k^2=(d-2)/W_k$,
$W_k\sim\chi^2(d)$ ($d$ degrees of freedom). To leading order
$\hat\tau=|\hat c|^2/\hat\sigma^2$ has relative variance
$(2/\tau+\varkappa_e)/N$, $\varkappa_e=2\E s_k^4-1$
($2e^{\varsigma^2}-1$; $2(d-2)/(d-4)-1$ for $d>4$), against
$(2/\tau+1)/N$, \eqref{eq:var} for $\tau$, when $e$ is Gaussian: only
the residual energy $\hat\sigma^2$ changes. This gives $r$. In the
spherical row one scale $s^2=(d-2)/W$, $W\sim\chi^2(d)$ with $d=3$, is
shared by all $N$ windows of a record; its row gives the coverage of
$b^2$ defined through $\E s^2$.

\begin{table*}[!t]
\centering
\caption{Null rejection rate at $0.05$ and coverage of \eqref{eq:ci},
true $\nu$ (T4, Section~S2.7; $K=20{,}000$, standard error $0.0015$);
limit $2\Phi(1.96/\sqrt r)-1$. For the spherical law the coverage is
that of $b^2$ defined through $\E s^2$, not of the record's own
$\tau=|\theta|^2/s^2$.}
\label{tab:t4resp}
\scriptsize
\setlength{\tabcolsep}{2.5pt}
\sbox0{\begin{tabular}{@{}lrrrrrrrrrrrrrrr@{}}
\toprule
& & \multicolumn{4}{c}{rejection at $0.05$} & \multicolumn{5}{c}{coverage, $b^2=0.5$} & \multicolumn{5}{c}{coverage, $b^2=0.8$}\\
\cmidrule(lr){3-6}\cmidrule(lr){7-11}\cmidrule(lr){12-16}
noise & $\varkappa_e$ & $8$ & $32$ & $128$ & $512$ & $8$ & $32$ & $128$ & $512$ & limit & $8$ & $32$ & $128$ & $512$ & limit\\
\midrule
circular Gaussian & $1$ & 0.0469 & 0.0529 & 0.0486 & 0.0493 & 0.9480 & 0.9496 & 0.9486 & 0.9491 & 0.9500 & 0.9497 & 0.9493 & 0.9505 & 0.9497 & 0.9500\\
log-normal, $\varsigma=0.5$ & $1.57$ & 0.0537 & 0.0504 & 0.0488 & 0.0455 & 0.9381 & 0.9304 & 0.9281 & 0.9263 & 0.9277 & 0.9269 & 0.9098 & 0.9042 & 0.9031 & 0.9049\\
log-normal, $\varsigma=1$ & $4.44$ & 0.0579 & 0.0553 & 0.0513 & 0.0504 & 0.8852 & 0.8509 & 0.8326 & 0.8212 & 0.8191 & 0.8301 & 0.7716 & 0.7358 & 0.7331 & 0.7200\\
complex $t$, $5$ d.o.f. & $5$ & 0.0577 & 0.0530 & 0.0498 & 0.0494 & 0.9105 & 0.8801 & 0.8560 & 0.8365 & 0.8005 & 0.8704 & 0.8230 & 0.7802 & 0.7511 & 0.6940\\
complex $t$, $3$ d.o.f. & $\infty$ & 0.0588 & 0.0558 & 0.0559 & 0.0488 & 0.8254 & 0.7021 & 0.5874 & 0.4946 & 0 & 0.7376 & 0.5723 & 0.4526 & 0.3636 & 0\\
spherical $t$, $3$ d.o.f. & -- & 0.0505 & 0.0486 & 0.0505 & 0.0465 & 0.6232 & 0.2998 & 0.1425 & 0.0723 & -- & 0.4827 & 0.2157 & 0.0993 & 0.0515 & --\\
\bottomrule
\end{tabular}}%
\ifdim\wd0>\textwidth\resizebox{\textwidth}{!}{\usebox0}\else\usebox0\fi
\end{table*}

\subsection*{S2.8\hspace{1em}T5: robustness}

Table~\ref{tab:t4} gives the rejection rates under the null for the
five designs and for the overlap runs of Section~S2.2.

\begin{table*}[!t]
\centering
\caption{Rejection rates under the null in T5 ($K=20{,}000$ replicates per
configuration, $L=256$ points per segment, DFT bins $f_1=26$,
$f_2=51$, $f_3=77$, $N=128$ non-overlapping segments; Monte Carlo
standard error $0.0015$). ``Hann'' denotes a symmetric Hann taper on
each segment, and $N_{\mathrm{eff}}=1/\E[\hat b^2]$ is the effective
number of independent segments. The AR innovations are Gaussian. In the
AR and Laplace rows all three series are redrawn with that law; in the
Hann row only the taper changes. The $50\%$ overlap row uses 255
windows with step 128; the MA(1) row reconstructs that dependence with
i.i.d.\ complex Gaussians.}
\label{tab:t4}
\footnotesize
\setlength{\tabcolsep}{4pt}
\begin{tabular}{@{}lrrrr@{}}
\toprule
input and response & KS $p$ & rejection at $0.05$ & $\E[\hat b^2]$ & $N_{\mathrm{eff}}$\\
\midrule
white Gaussian               & 0.024 & 0.0491 & 0.00767 & 130.3\\
AR(1), $\phi=0.5$            & 0.100 & 0.0503 & 0.00785 & 127.5\\
AR(1), $\phi=0.8$            & 0.120 & 0.0513 & 0.00791 & 126.5\\
white Laplace                & 0.127 & 0.0512 & 0.00789 & 126.8\\
white Gaussian, Hann         & 0.818 & 0.0530 & 0.00786 & 127.2\\
white Gaussian, $50\%$ overlap & 0.000 & 0.0918 & 0.00493 & 202.9\\
MA(1) reconstruction         & 0.000 & 0.0904 & 0.00489 & 204.4\\
\bottomrule
\end{tabular}
\end{table*}

\subsection*{S2.9\hspace{1em}T6: misspecified inputs}

In Table~\ref{tab:t5-full} only the law of $(u,v)$ in
\eqref{eq:t6signal} is changed. The four laws have energy mean $1$; the
table gives their energy variances $\varkappa=\Var|u_kv_k|^2/\nu_a^2$ and
the Monte Carlo estimates of $\varkappa$.

\begin{table*}[!t]
\centering
\caption{Coverage of the scale-free interval \eqref{eq:cisf} over the
full T6 grid; nominal $0.95$, $K=10{,}000$ per cell, Monte Carlo
standard error $0.0022$. K is the compound-Gaussian law
$|u|^2=A_0\,\mathrm{Exp}(1)$ with $A_0\sim\Gamma(0.5)/0.5$; the last
row has Gaussian ordinates that are correlated across channels with
$\rho=0.5$, and there $b^2$ is the coherence-type value
$\tau\nu_a/(1+\tau\nu_a)$ with $\nu_a=1+\rho^2$. The columns $\varkappa$ and $\hat\varkappa$ give
the exact energy variance and its Monte Carlo estimate from
$2\times10^5$ draws; the fourth column is the exact energy variance relative to
the tabulated one, $\Var(\xi)/(3/N)=\varkappa/3$. The conditional
interval with the true $\nu$ is between $0.9456$ and $0.9529$ in every
cell. An empty acceptance set is counted as not covering.}
\label{tab:t5-full}
\footnotesize
\setlength{\tabcolsep}{4pt}
\begin{tabular}{@{}lrrrrrrrrr@{}}
\toprule
& & & & \multicolumn{2}{c}{$N=8$} & \multicolumn{2}{c}{$N=16$} & \multicolumn{2}{c}{$N=32$}\\
\cmidrule(lr){5-6}\cmidrule(lr){7-8}\cmidrule(lr){9-10}
input law & $\varkappa$ & $\hat\varkappa$ & $\Var(\xi)/(3/N)$ & $b^2=0.5$ & $0.8$ & $0.5$ & $0.8$ & $0.5$ & $0.8$\\
\midrule
circular Gaussian    & $3$ & $3.00$ & $1.00$  & 0.9477 & 0.9477 & 0.9527 & 0.9497 & 0.9487 & 0.9474\\
$|u|^2\sim\Gamma(2)/2$ & $1.25$ & $1.25$ & $0.42$ & 0.9734 & 0.9803 & 0.9753 & 0.9820 & 0.9796 & 0.9846\\
K, shape $0.5$       & $35$ & $37.70$ & $11.67$ & 0.8093 & 0.7066 & 0.7432 & 0.6674 & 0.7078 & 0.6179\\
Gaussian, $\rho=0.5$ & $4.28$ & $4.25$ & $1.43$  & 0.9354 & 0.9278 & 0.9325 & 0.9224 & 0.9293 & 0.9245\\
\bottomrule
\end{tabular}
\end{table*}

\subsection*{S2.10\hspace{1em}T7: interval comparison}

\begin{table*}[t]
\centering
\caption{Coverage and mean width (in parentheses) of the nominal
$95\%$ intervals of T7 ($K=10{,}000$ per cell, $B=1000$, Monte Carlo
standard error $0.0022$), defined in Section~S2.10. Upper panel:
exact-$F$ with the true $\nu=1$ and with $\hat\nu$ pooled over $M$ bins
per factor, exact-$F_p$ and sf; middle panel: the classical intervals
and the two variants of $a\chi^2$ (coverage only), whose acceptance sets are empty in up
to $17.6\%$ ($a\chi^2$-bc, $N=8$, $b^2=0.2$) and $21.6\%$ ($a\chi^2$-H,
$N=8$, $b^2=0.8$) of replicates; lower panel: the constant-modulus
control at $N=32$ (seed 20261208), where exact-$F_p$ coincides with
exact-$F$ and $a\chi^2$-H with $a\chi^2$. An empty acceptance set is
counted as not covering, with width $0$.
The $b^2=0$ cell is excluded because the parameter lies on the
boundary.}
\label{tab:coverage}
\scriptsize
\setlength{\tabcolsep}{2pt}
\sbox0{\begin{tabular}{@{}ccrrrrrr@{}}
\toprule
& & \multicolumn{4}{c}{exact-$F$} & & \\
\cmidrule(lr){3-6}
$N$ & $b^2$ & true $\nu$ & $\hat\nu$, $M=1$ & $\hat\nu$, $M=10$ & $\hat\nu$, $M=100$ & exact-$F_p$ & sf\\
\midrule
8 & 0.20 & 0.9505 (0.5225) & 0.9346 (0.4942) & 0.9494 (0.5194) & 0.9503 (0.5221) & 0.9295 (0.4843) & 0.9498 (0.6172)\\
 8 & 0.50 & 0.9488 (0.5911) & 0.8782 (0.5566) & 0.9410 (0.5877) & 0.9482 (0.5908) & 0.8540 (0.5443) & 0.9483 (0.6806)\\
 8 & 0.80 & 0.9492 (0.3759) & 0.7955 (0.3751) & 0.9355 (0.3765) & 0.9485 (0.3759) & 0.7550 (0.3751) & 0.9498 (0.4948)\\
16 & 0.20 & 0.9495 (0.4082) & 0.9282 (0.3932) & 0.9467 (0.4071) & 0.9497 (0.4081) & 0.9165 (0.3865) & 0.9497 (0.4791)\\
16 & 0.50 & 0.9498 (0.4358) & 0.8767 (0.4193) & 0.9421 (0.4342) & 0.9490 (0.4356) & 0.8456 (0.4132) & 0.9536 (0.5341)\\
16 & 0.80 & 0.9513 (0.2242) & 0.8004 (0.2302) & 0.9347 (0.2249) & 0.9495 (0.2244) & 0.7539 (0.2321) & 0.9539 (0.3436)\\
32 & 0.20 & 0.9505 (0.3110) & 0.9270 (0.3031) & 0.9495 (0.3102) & 0.9501 (0.3109) & 0.9191 (0.2992) & 0.9503 (0.3601)\\
32 & 0.50 & 0.9513 (0.3064) & 0.8750 (0.3005) & 0.9437 (0.3058) & 0.9510 (0.3063) & 0.8368 (0.2979) & 0.9494 (0.3985)\\
32 & 0.80 & 0.9505 (0.1459) & 0.7971 (0.1493) & 0.9348 (0.1463) & 0.9482 (0.1460) & 0.7493 (0.1507) & 0.9466 (0.2405)\\
\bottomrule
\end{tabular}}%
\ifdim\wd0>\textwidth\resizebox{\textwidth}{!}{\usebox0}\else\usebox0\fi

\medskip
\sbox0{\begin{tabular}{@{}ccrrrrrrr@{}}
\toprule
$N$ & $b^2$ & Haubrich & Wald & $a\chi^2$ & prod-$\chi'^2$ & bootstrap & $a\chi^2$-bc & $a\chi^2$-H\\
\midrule
 8 & 0.20 & 0.8828 (0.4449) & 0.8262 (0.5143) & 0.9350 (0.4254) & 0.9448 (0.5817) & 0.8943 (0.6942) & 0.7664 & 0.8805\\
 8 & 0.50 & 0.7468 (0.4343) & 0.7646 (0.5116) & 0.7856 (0.4674) & 0.8979 (0.7027) & 0.9050 (0.7987) & 0.7364 & 0.6095\\
 8 & 0.80 & 0.4845 (0.2174) & 0.7324 (0.2866) & 0.4990 (0.2722) & 0.8081 (0.6935) & 0.8968 (0.8301) & 0.4897 & 0.2139\\
16 & 0.20 & 0.8831 (0.3597) & 0.8547 (0.4021) & 0.9041 (0.3413) & 0.9294 (0.4621) & 0.9336 (0.5194) & 0.8223 & 0.8557\\
16 & 0.50 & 0.7473 (0.3349) & 0.8024 (0.3990) & 0.7655 (0.3553) & 0.8865 (0.5783) & 0.9118 (0.6634) & 0.7366 & 0.5878\\
16 & 0.80 & 0.4882 (0.1344) & 0.7523 (0.1992) & 0.4977 (0.1503) & 0.7835 (0.5087) & 0.8969 (0.6896) & 0.4932 & 0.1990\\
32 & 0.20 & 0.8919 (0.2805) & 0.8843 (0.3107) & 0.9025 (0.2693) & 0.9257 (0.3549) & 0.9351 (0.3931) & 0.8577 & 0.8452\\
32 & 0.50 & 0.7416 (0.2426) & 0.8165 (0.2918) & 0.7535 (0.2535) & 0.8694 (0.4449) & 0.9115 (0.5272) & 0.7356 & 0.5679\\
32 & 0.80 & 0.4937 (0.0872) & 0.7477 (0.1393) & 0.4977 (0.0915) & 0.7628 (0.3678) & 0.9008 (0.5477) & 0.4939 & 0.1906\\
\bottomrule
\end{tabular}}%
\ifdim\wd0>\textwidth\resizebox{\textwidth}{!}{\usebox0}\else\usebox0\fi

\medskip
\sbox0{\begin{tabular}{@{}ccrrrrrrr@{}}
\toprule
$N$ & $b^2$ & exact-$F$ & sf & Haubrich & Wald & $a\chi^2$ & prod-$\chi'^2$ & bootstrap\\
\midrule
32 & 0.20 & 0.9504 (0.3047) & 0.9763 (0.3666) & 0.9276 (0.2857) & 0.9195 (0.3177) & 0.9378 (0.2740) & 0.9804 (0.3641) & 0.9142 (0.3141)\\
32 & 0.50 & 0.9474 (0.2988) & 0.9917 (0.4018) & 0.8793 (0.2415) & 0.9205 (0.2913) & 0.8951 (0.2541) & 0.9966 (0.4645) & 0.8983 (0.2799)\\
32 & 0.80 & 0.9543 (0.1432) & 0.9992 (0.2322) & 0.7379 (0.0795) & 0.9164 (0.1319) & 0.7431 (0.0830) & 0.9999 (0.4012) & 0.8923 (0.1255)\\
\bottomrule
\end{tabular}}%
\ifdim\wd0>\textwidth\resizebox{\textwidth}{!}{\usebox0}\else\usebox0\fi
\end{table*}

\begin{table*}[!t]
\centering
\caption{Phase-randomization test of $b^2=0$ (T7, $K=10{,}000$ per
cell). At $b^2=0$ the rejection rate is the size; elsewhere it is the
power. The surrogates keep the moduli of the window triples and redraw
their arguments i.i.d.\ uniform (Section~\ref{sec:haubrich}).}
\label{tab:phase}
\small
\setlength{\tabcolsep}{8pt}
\begin{tabular}{@{}lrrrr@{}}
\toprule
$N$ & size ($b^2=0$) & power $b^2=0.2$ & power $b^2=0.5$ & power $b^2=0.8$\\
\midrule
 8 & 0.0511 & 0.2410 & 0.6533 & 0.9599\\
16 & 0.0541 & 0.5435 & 0.9607 & 0.9999\\
32 & 0.0497 & 0.8831 & 0.9999 & 1.0000\\
\bottomrule
\end{tabular}
\end{table*}

\begin{table*}[!t]
\centering
\caption{Coverage of nominal $95\%$ intervals on the same windows (T8,
$K=10{,}000$ per cell, Monte Carlo standard error $0.0022$); mean
widths are in parentheses for the bicoherence columns. The MSC column
marked ``coherence'' is the control on Gaussian coherence data (coverage
only; the control does not depend on $b^2$); the others use
$a_k=X_kY_k$.}
\label{tab:t7sup}
\footnotesize
\setlength{\tabcolsep}{4pt}
\begin{tabular}{@{}ccrrrr@{}}
\toprule
$N$ & $b^2$ & MSC (coh.) & MSC (bic.) & conditional & plug-in\\
\midrule
16 & 0.20 & 0.950 & 0.930 (0.423) & 0.953 (0.409) & 0.918 (0.387)\\
16 & 0.50 & 0.950 & 0.903 (0.464) & 0.949 (0.436) & 0.852 (0.413)\\
16 & 0.80 & 0.950 & 0.872 (0.281) & 0.948 (0.224) & 0.761 (0.233)\\
32 & 0.20 & 0.956 & 0.929 (0.323) & 0.948 (0.311) & 0.914 (0.300)\\
32 & 0.50 & 0.952 & 0.896 (0.339) & 0.952 (0.308) & 0.843 (0.299)\\
32 & 0.80 & 0.951 & 0.865 (0.187) & 0.949 (0.146) & 0.749 (0.150)\\
64 & 0.20 & 0.949 & 0.927 (0.238) & 0.949 (0.228) & 0.911 (0.223)\\
64 & 0.50 & 0.950 & 0.892 (0.242) & 0.952 (0.215) & 0.836 (0.212)\\
64 & 0.80 & 0.949 & 0.863 (0.128) & 0.949 (0.099) & 0.756 (0.101)\\
\bottomrule
\end{tabular}
\end{table*}

\emph{Interval definitions.} The eight intervals are: exact-$F$, the
inversion \eqref{eq:ci} with the noncentrality conditioned on the
realized regressor energy, $\lambda(b^2)=2b^2\|a\|^2/((1-b^2)\nu)$,
with the true $\nu=1$ and, as exact-$F(\hat\nu,M)$, with
$\hat\nu=\bar S_X\bar S_Y$, where $\bar S_X$ ($\bar S_Y$) is the
average periodogram of the first (second) input over the $N$ windows,
pooled over $M=1$, $10$ or $100$ bins including the own bin; exact-$F_p$, the same with the plug-in
$\lambda=2Nb^2/(1-b^2)$; sf, the scale-free interval of
Corollary~\ref{cor:nufree}, which mixes the row-exact law over the
tabulated law of $\xi=\|a\|^2/(N\nu_a)$ and supplies no $\nu$;
Haubrich, the large-$N$ limit
$2Q\sim\chi'^2(2,2Nb^2/(1-b^2))$; Wald,
$\hat b^2\pm1.96\sqrt{\hat b^2(1-\hat b^2)^2(2-\hat b^2)/N}$;
$a\chi^2$, the law of Elgar and Sebert for the coherence-type
estimator (their eq.~(1)), $\hat b^2\sim a\chi^2(\nu)$ with
$a=\E\hat b^2/\nu$, $\nu=2(\E\hat b^2)^2/\Var\hat b^2$ (eq.~(7)),
$\E\hat b^2=b^2$, $\Var\hat b^2=(4b^2/\mathrm{dof})(1-b^2)^3$
(eq.~(5)) and $\mathrm{dof}=2N$, so $\nu=Nb^2/(1-b^2)^3$ (eq.~(8)) and
$a=(1-b^2)^3/N$, inverting $p(b^2)=\Pr(a\chi^2(\nu)\ge\hat b^2)$ with
equal tails;
prod-$\chi'^2$, the inversion of the large-$N$ limit \eqref{eq:nc2},
$2N\hat b^2_{\mathrm{H}}/(1-b^2)\sim\chi'^2(2,2Nb^2/(1-b^2))$; and the
bootstrap percentile interval from resampling the $N$ windows. The
spectrum is flat, so each further bin of $\hat\nu$ adds $N$ i.i.d.\
$\CN(0,1)$ ordinates per factor, drawn from a separate seed, 20261210,
so that the other columns are unchanged. The interval with $\hat\nu$ is exact for
$b^2_{\hat\nu}$ (Remark~\ref{rem:citarget}); its coverage is counted
for $b^2$. The
function $p$ of the $a\chi^2$ interval is not monotone in $b^2$ at large
$\hat b^2$, but it dips only where $p<0.005$, and the acceptance set is
an interval for every $\hat b^2$ on a grid of step $0.001$. Two
variants of the $a\chi^2$ interval were run on the same replicates:
$a\chi^2$-bc subtracts the bias $(2/\mathrm{dof})(1-\hat b^2)^2$ of
their eq.~(4) at the observed value before inverting, as in their
Section~3.3, and $a\chi^2$-H applies the same law to the product form
\eqref{eq:haubrich}. The likelihood limits of their Section~3.3 use the same law and variance
and were not run. At the excluded $b^2=0$ the equal-tailed intervals
of \eqref{eq:ci} are empty with probability $\alpha/2$ and exclude it
with probability $\alpha/2$.

\emph{Constant-modulus control.} The cells at $N=32$ were repeated with
input ordinates of unit modulus, $u_k=e^{i\phi_k}$ and $v_k=e^{i\psi_k}$
with $\phi_k,\psi_k$ i.i.d.\ uniform (phase-coupled sinusoids; same $K$
and $B$, seed 20261208). Then $\|a\|^2=N\nu_a$ exactly ($\varkappa=0$),
exact-$F_p$ coincides with exact-$F$, and \eqref{eq:haubrich} with
\eqref{eq:est}. The lower
panel of Table~\ref{tab:coverage} gives the coverage and mean widths.

\subsection*{S2.11\hspace{1em}T8: transfer of the MSC interval}

Table~\ref{tab:t7sup} gives the coverage and mean widths. The
distribution function of \citet[eq.~(3)]{WangTang2004}, which the
MSC interval inverts, agrees with the negative-binomial form of
\eqref{eq:wtmix} to $10^{-14}$ and, at $b^2=0$, with
$\mathrm{Beta}(1,N-1)$ to $10^{-15}$.

\end{document}